\documentclass[aps,prd,reprint,superscriptaddress,floatfix]{revtex4-2}

\usepackage[T1]{fontenc}
\usepackage{lmodern}
\usepackage{amsmath,amssymb}
\usepackage{bm}
\usepackage{graphicx}
\usepackage{microtype}
\usepackage{placeins}
\usepackage{xcolor}
\usepackage[colorlinks=true,allcolors=blue]{hyperref}

\begin{document}

\title{Fractional Fourier Dechirp Filtering for Gravitational-Wave Transients}

\author{Zhaoren Zhou}
\affiliation{
Shangxing Innovation Division,
Tianjin University of Science and Technology,
Tianjin 300457, China
}

\author{He Wang}
\email{hewang@ucas.ac.cn}
\affiliation{
International Centre for Theoretical Physics Asia-Pacific (ICTP-AP),
University of Chinese Academy of Sciences (UCAS), Beijing, China
}
\affiliation{Taiji Laboratory for Gravitational Wave Universe
(Beijing/Hangzhou), University of Chinese Academy of Sciences (UCAS), Beijing,
China}

\date{\today}

\begin{abstract}

For a compact-binary candidate, reconstruction without a
prescribed waveform template can provide a complementary check of the
morphology inferred from the same detector strain. We investigate when correcting for
frequency drift within analysis windows improves the recovery of the
time-domain waveform from noisy strain. We present the FrFT Dechirp
Filter (FDF) for single-detector reconstruction. FDF estimates the local chirp rate by
minimizing R\'enyi entropy over fractional Fourier transform orders.
The estimated rate defines a unitary dechirp transform within each
analysis window. Reference-noise statistics guide sparse coefficient
selection and event identification, and weighted overlap-add
synthesis combines the inverse transforms into a waveform.
In controlled binary black hole (BBH) injections at a
signal-to-noise ratio (SNR) of 20 and a window length of 1024 samples,
FDF improves the reconstruction overlap over its zero-chirp-rate
Fourier limit in all six tested combinations of two masses and three
independent noise pairs.
For the $40+40\,M_\odot$ injections in this comparison, the two
methods cover nearly all the injected energy and FDF reduces the
normalized waveform error in all three noise pairs.
The relative gain across window lengths varies with the noise pair.
In separate Monte Carlo injection experiments with fixed reference
noise, at SNR 30 the mean overlap increases from 0.918 to 0.932 for BBH
signals and from 0.169 to 0.310 for binary neutron star (BNS) signals.
Injections into LIGO off-source noise and reconstructions of GW150914,
GW241011\_233834, and GW170817 illustrate the method on detector data.
For GW170817, the instantaneous-frequency estimates follow portions
of the inspiral track, with gaps in the time-domain reconstruction.

\end{abstract}


\maketitle
\section{Introduction}
\label{sec:introduction}

Gravitational-wave (GW) observations of compact binary coalescences
(CBCs) probe compact objects and strong-field gravity~\cite{gw150914,gw170817,gwtc-1}.
These observations rely on ground-based detectors such as Advanced LIGO,
Advanced Virgo, and KAGRA~\cite{ligo,virgo,kagra}.
When an accurate waveform model is available, matched filtering
exploits phase coherence between the expected waveform and the detector
strain and is a standard technique for CBC searches~\cite{findchirp,ligo-noise-guide}.
Once a candidate has been identified, reconstructing a waveform
without prescribing a source template provides a complementary check
of the signal morphology~\cite{BayesWave-apply,cWB-apply}. Such a check
depends on which portions of the waveform can be reconstructed with
sufficient fidelity in the measured noise. We investigate whether local
dechirping improves the recovery of compact-binary chirps and under
which analysis and signal conditions the gain persists.

Many unmodeled analyses identify localized excess power in a
time-frequency representation. Detector-network coherence provides
additional information for distinguishing astrophysical signals from
instrumental transients~\cite{cWB,ligo-noise-guide}.
Coherent WaveBurst (cWB) uses a multiresolution time-frequency
representation and reconstructs coherent network responses by
constrained maximum likelihood~\cite{cWB}.
BayesWave uses a Bayesian expansion in wavelets or chirplets for signal
reconstruction, glitch modeling, and uncertainty
estimation~\cite{BayesWave-1,BayesWave-2}.
A transform adapted to the local signal morphology can concentrate
signal power in fewer coefficients~\cite{gw-chirplet,chirplet,frft-almeida}.

During the inspiral of a quasicircular binary, gravitational radiation
drives an increase in the orbital and GW frequencies~\cite{blanchet-energy,blanchet-pn,findchirp}.
The frequency evolution depends on the chirp mass, and the chirp rate
increases toward merger in the leading post-Newtonian
description~\cite{blanchet-pn}.
Lower-mass binaries, including binary neutron star (BNS) systems, can
spend longer in the sensitive band and trace extended time-frequency
tracks~\cite{gw170817,blanchet-pn,gw-chirplet}.
In a short-time Fourier transform, frequency evolution within a window
can spread signal power across multiple frequency
bins~\cite{cohen-tf,frft-capus}.
At a given noise level, this spread can move signal power
into coefficients that fall below a reconstruction threshold. A
representation that compensates for the local drift can concentrate that
power, provided the frequency evolution is approximately linear and
the chirp rate is resolved by the analysis grid.
Wavelets provide a multiresolution
representation~\cite{mallat-wavelet}.
Chirplets incorporate linear frequency evolution explicitly into the
analysis functions~\cite{chirplet} and have been used for GW waveform
reconstruction in BayesWave~\cite{gw-chirplet}.
In the best chirplet-chain search, Chassande-Mottin and
Pai~\cite{chassande2006bcc} used dynamic programming to maximize a
time-frequency detection statistic over chains with continuous
frequency and bounds on the chirp rate and its variation.

Here we use the local chirp rate to construct a unitary analysis
transform.
The fractional Fourier transform (FrFT) generalizes the Fourier
transform and can be interpreted as a rotation in time-frequency
phase space~\cite{frft-almeida,frft-lohmann}.
The fractional order determines the rotation angle. An order matched to
a linear chirp can concentrate the signal in the fractional
domain~\cite{frft-ozaktas,frft-capus}.
Since the chirp rate of a CBC signal evolves with time, we estimate it
locally within each analysis window.
We use the FrFT for this estimation and construct the analysis and
synthesis operators separately, a distinction that avoids relying on
the numerical invertibility of the discretized FrFT used in the
search~\cite{frft-ozaktas,frft-discrete}.
The estimated rate determines a quadratic phase demodulation followed by
a normalized discrete Fourier transform. The two operations define the
unitary transform at the core of the FrFT Dechirp Filter (FDF).
FDF uses reference noise to calibrate the geometry, coefficient
selection, and window triggering. It associates the triggering windows
in time and combines their inverse transforms by weighted overlap-add
to reconstruct a transient in the whitened strain of one detector.

We evaluate the effect of chirp-rate adaptation within the
reconstruction pipeline by comparing FDF
with a Fourier baseline (FFT-only) that fixes the chirp rate at zero.
In controlled injections we compare waveform error and recovered
support as well as overlap. This distinguishes gains obtained when
both reconstructions already cover the signal from gains associated
with selecting a different event. Paired Monte Carlo experiments
extend the overlap comparison across source parameters. Injections into
LIGO off-source noise extend the comparison to measured detector noise,
and on-source reconstructions illustrate the recovered morphology.
The window and event statistics serve to select data for
reconstruction. Event-level search performance requires separate
evaluation.

Section~\ref{sec:FDF} describes the method.
Section~\ref{sec:numerical_validation} tests the numerical accuracy of
the dechirp transform and examines chirp-rate estimation and its role
in waveform recovery.
Section~\ref{sec:monte-carlo} reports paired BBH and BNS Monte Carlo
reconstructions.
Section~\ref{sec:real-data} presents real-noise injections and on-source
reconstructions.
Sections~\ref{sec:discussion} and~\ref{sec:conclusion} discuss the
results and summarize the conclusions.

\section{The FrFT Dechirp Filter}
\label{sec:FDF}

The FrFT Dechirp Filter (FDF) is a template-free analysis framework 
that takes single-detector strain data and an independent reference 
noise segment as inputs, and produces an event-level reconstructed 
waveform in the whitened strain domain. The local chirp rate sets a unitary signal representation for window
selection and waveform reconstruction.

\subsection{Data conditioning and windowing}
\label{sec:preparing}

For a single GW detector, the observed strain data $s(t)$ 
can be expressed as the superposition of 
a potential GW signal and instrumental noise. We consider 
the following two statistical hypotheses:
\begin{equation}
 \begin{aligned}
     \mathcal{H}_0 &: s(t)=n(t),\\[4pt]
    \mathcal{H}_1 &: s(t)=h(t;\boldsymbol{\theta})+n(t),
 \end{aligned}
 \label{eq:hypotheses}
\end{equation}
where $n(t)$ is the detector noise and $h(t;\boldsymbol{\theta})$ is 
the potential GW signal determined by unknown parameters $\boldsymbol{\theta}$. 
The parameterized notation $h(t;\boldsymbol{\theta})$ is introduced
solely to describe the underlying physical signal. FDF neither assumes 
a prescribed waveform model nor searches over $\boldsymbol{\theta}$, 
but instead exploits the local time-frequency structure of the observed strain data.
In addition, we introduce an independent reference noise stream $r(t)=n_r(t)$ 
to estimate the background statistical properties under the null hypothesis
$\mathcal{H}_0$, where $n_r(t)$ has statistical properties similar to 
those of the noise to be analyzed but is taken from 
an independent noise realization or a nonoverlapping data segment.

A supplied noise power spectral density (PSD) $\widehat{S}_n(f)$
defines a common whitening operator $\mathcal{W}_{\widehat{S}_n}$ for the strain
and reference-noise streams. Both input streams are Tukey-tapered before
whitening, and edge samples are discarded after whitening.
\begin{equation}
    x^s(t)=\mathcal{W}_{\widehat{S}_n}\,s(t),
    \quad
    x^r(t)=\mathcal{W}_{\widehat{S}_n}\,r(t) \,.
 \label{eq:whitening}
\end{equation}

Let the duration of the analysis data segment be $T$ 
and the sampling frequency be $f_s$. 
Then the sampling interval $\Delta t$ and 
the total number of samples $N$ satisfy
$\Delta t=1/f_s$ and $N=T f_s$ for the retained segment.

Assuming that the reference-noise segment and the analysis data segment 
have equal duration, we obtain two discrete real-valued sequences:

\begin{equation}
    x^s[n],\,x^r[n]\in\mathbb{R},
    \quad
    n=0,1,\ldots,N-1.
    \label{eq:discrete}
\end{equation}

\begin{figure}[!tb]
  \centering
  \includegraphics[width=\columnwidth]{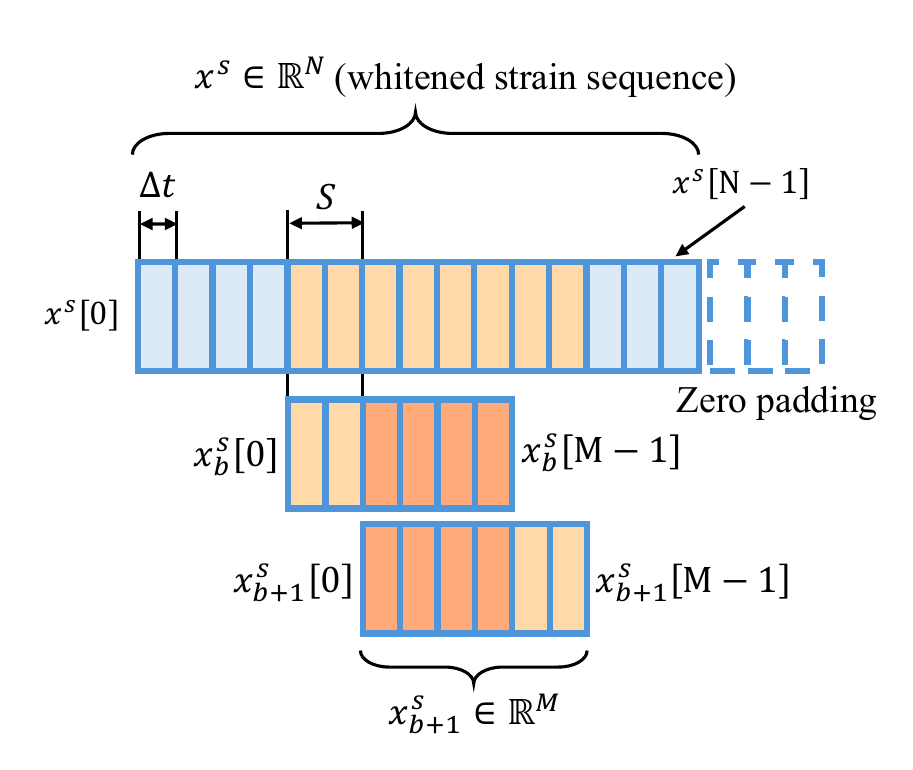}
  \caption{Schematic illustration of overlapping windowing 
    using the whitened strain sequence $x^s$ as an example. 
    The sequence consists of $N$ samples and is divided into 
    analysis windows of length $M$ with stride $S$. 
    The $b$-th window starts at sample index $s_b=bS$.}
  \label{fig:windowing}
\end{figure}

As shown in Fig.~\ref{fig:windowing}, both sequences 
are divided into overlapping analysis windows of length 
$M$ with stride $S$, where $1\leq S<M$.
The figure illustrates two adjacent windows of the whitened 
strain sequence $x^s$ with $M=6$, $S=2$, and $b=3$, 
where the darker shading marks the $M-S$ shared samples.
The starting sample index of the $b$-th window is 
$s_b=bS$, and the corresponding windowed sequences 
are defined as
\begin{equation}
 \begin{aligned}
    x^s_b[m]=x^s[s_b+m],
    \quad
    m=0,1,\ldots,M-1, \\[4pt]
    x^r_b[m]=x^r[s_b+m],
    \quad
    m=0,1,\ldots,M-1,
 \end{aligned}
 \label{eq:split-window}
\end{equation}
where $x^s_b,\,x^r_b\in\mathbb{R}^M$. The window length is fixed, 
and the corresponding duration is $T_w=M/f_s$.
We multiply each extracted window by the same Tukey analysis
taper. The window vectors in the subsequent transforms denote these
tapered samples.

To ensure complete coverage of the original sequences,
zero padding is applied at the end of both sequences
when the final analysis window extends beyond the last
sample. Specifically, we set $x^s[n]=x^r[n]=0$ for $n\geq N$.
The total number of windows in each sequence is then
\begin{equation}
    B=\max\left\{
        1,\left\lceil\frac{N-M}{S}\right\rceil+1
    \right\}.
    \label{windows-num}
\end{equation}

Let the GPS start time of the analysis data segment be $t_0$. Then the time interval 
$I_b$ and center time of the $b$-th window $t_b$ are defined as

\begin{equation}
    I_b=\left[t_0+\frac{s_b}{f_s},\,t_0+\frac{s_b+M}{f_s}\right),
 \label{eq:time-interval}
\end{equation}

\begin{equation}
    t_b=t_0+\frac{s_b+(M-1)/2}{f_s} \, .
 \label{eq:window-center-time}
\end{equation}

Thus, we obtain the window sequence
$\{x^s_b,\,x^r_b\}_{b=0}^{B-1}$
for subsequent analysis.

\subsection{FrFT geometry and local chirp-rate estimation}
\label{sec:frft-geometry}

To establish the geometric basis of local chirp-rate estimation, 
we first consider the noise-free signal $h(t;\boldsymbol{\theta})$ 
under the signal hypothesis $\mathcal{H}_1$ defined in 
Eq.~\eqref{eq:hypotheses}. A signal with time-dependent amplitude 
and phase can be expressed as
\begin{equation}
    h(t;\boldsymbol{\theta})=A(t)\cos\phi(t),
\end{equation}
where $A(t)$ and $\phi(t)$ denote the amplitude and phase, 
respectively. Its instantaneous frequency and chirp rate 
are defined as
\begin{equation}
    f(t)=\frac{1}{2\pi}\dot{\phi}(t),
    \qquad
    k_f(t)=\dot{f}(t) \, .
\end{equation}

Although the frequency evolution of a GW signal is generally 
nonlinear, its local behavior can be characterized through 
a Taylor expansion of the phase. For the $b$-th analysis 
window centered at $t_b$ defined in 
Eq.~\eqref{eq:window-center-time}, we introduce the local time 
coordinate $\tau=t-t_b$ and expand the phase as
\begin{equation}
    \phi(t_b+\tau)
    =
    \phi_b+2\pi f_b\tau
    +\pi k_{f,b}\tau^2
    +\mathcal{O}(\tau^3),
\end{equation}
where $\phi_b=\phi(t_b)$, $f_b=f(t_b)$, and 
$k_{f,b}=k_f(t_b)$. When the higher-order phase terms 
are negligible within the analysis window, the local 
signal reduces approximately to a linear chirp:
\begin{equation}
    h_b(\tau)\approx
    A_b(\tau)\cos
    \left(
        \phi_b+2\pi f_b\tau+\pi k_{f,b}\tau^2
    \right),
 \label{eq:local-chirp}
\end{equation}
where $A_b(\tau)=A(t_b+\tau)$.

The local frequency evolution is thus encoded in the 
quadratic phase term, whose coefficient is determined 
by the local chirp rate. Since the FrFT kernel also 
contains a quadratic phase term, an appropriate choice 
of fractional order can compensate for the quadratic 
phase of the positive-frequency signal component, 
thereby promoting coefficient concentration in the 
fractional domain. Under the coordinate normalization 
adopted in this work, the cancellation condition 
establishes the correspondence
\begin{equation}
    k_f(\alpha)
    =
    \frac{f_s}{T_w}
    \tan\left[\frac{\pi}{2}(\alpha-1)\right] \, .
    \label{eq:alpha_kf}
\end{equation}

The detailed derivation is provided in 
Appendix~\ref{app:chirp_mapping}. This correspondence 
allows local chirp-rate estimation to be formulated 
as a search for the fractional order that best matches 
the local frequency evolution of the signal.

To implement this geometric search on the discrete 
windowed data defined in Sec.~\ref{sec:preparing}, 
we introduce a finite set of candidate fractional orders,
\begin{equation}
    \mathcal{A}
    =
    \{\alpha_0,\alpha_1,\ldots,\alpha_{A-1}\},
\end{equation}
which determines the accessible range and resolution 
of chirp-rate estimation through Eq.~\eqref{eq:alpha_kf}.
For each $\alpha\in\mathcal{A}$, we define 
$G_\alpha\in\mathbb{C}^{K\times M}$ as the discrete 
FrFT operator obtained by discretizing the continuous 
FrFT kernel on a normalized centered coordinate grid, 
as detailed in Appendix~\ref{app:frft_operator}. 
The operator $G_\alpha$ is used exclusively for geometric 
estimation rather than subsequent waveform reconstruction.

Returning to the statistical formulation in 
Eq.~\eqref{eq:hypotheses}, the observed strain contains 
both the potential GW signal and detector noise. 
To characterize the fractional-domain structure of the 
observed strain relative to the noise background, we apply 
the same operator to the strain and reference-noise windows:
\begin{equation}
    X_{b,\alpha}^s=G_{\alpha}x_b^s,
    \qquad
    X_{b,\alpha}^r=G_{\alpha}x_b^r,
    \label{eq:seq-frft-geometry}
\end{equation}
where $X_{b,\alpha}^s,\,X_{b,\alpha}^r\in\mathbb{C}^K$, 
with $K$ denoting the number of fractional-domain coefficients.
Their $k$-th complex coefficients are denoted by 
$X_{b,\alpha,k}^s$ and $X_{b,\alpha,k}^r$, respectively.
In this work, we take $K=M$.

Under the local linear-chirp approximation in 
Eq.~\eqref{eq:local-chirp}, the geometric matching 
condition in Eq.~\eqref{eq:alpha_kf} indicates that 
an appropriate fractional order $\alpha$ can compensate 
for the local quadratic phase, thereby promoting power 
concentration in the fractional-domain coefficients 
defined in Eq.~\eqref{eq:seq-frft-geometry}. 
This concentration provides a criterion for identifying 
the fractional order associated with the local chirp rate.
To quantify it independently of the overall coefficient 
power, we define the normalized power distribution as
\begin{equation}
    p_{b,\alpha,k}^{d}=
    \frac{|X_{b,\alpha,k}^{d}|^2}
    {\sum_{j=0}^{K-1}|X_{b,\alpha,j}^{d}|^2},
    \qquad d\in\{s,r\},
    \label{eq:normal-coeff-power}
\end{equation}
where $k=0,1,\ldots,K-1$, and the superscripts $s$ and $r$ 
refer to the observed strain and reference noise, respectively.

In time-frequency analysis, R\'enyi entropy provides 
an information-theoretic measure of signal complexity 
and energy concentration~\cite{renyi1961entropy,baraniuk2001renyi}.
In particular, its second-order form directly characterizes 
the quadratic concentration of a normalized power distribution.
We therefore employ the second-order R\'enyi entropy 
($H_2$-entropy), defined as
\begin{equation}
    H_{2,b}^{d}(\alpha)=
    -\ln\left[
        \sum_{k=0}^{K-1}
        \left(p_{b,\alpha,k}^{d}\right)^2
    \right] \, .
    \label{eq:Renyi-entropy}
\end{equation}

The entropy satisfies $0\leq H_2\leq\ln K$, with the lower 
and upper bounds corresponding to a single-coefficient 
concentration and a uniform power distribution, respectively.
Moreover, $\exp(H_2)$ represents the effective number of 
contributing coefficients.

\begin{figure}[!tb]
    \centering
    \includegraphics[width=\columnwidth]{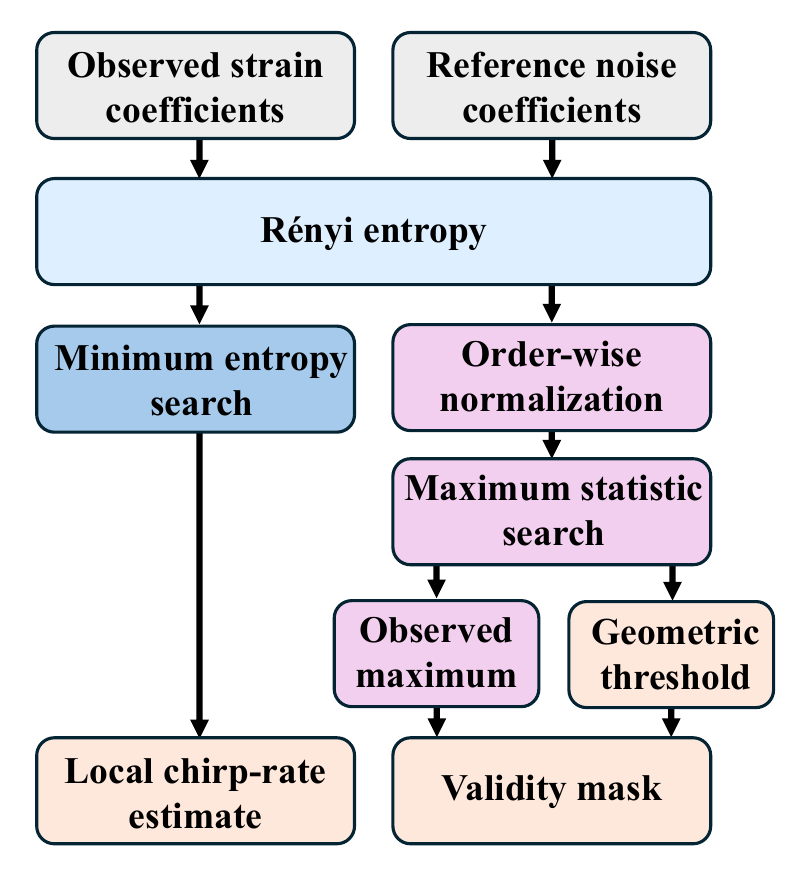}
    \caption{Schematic illustration of local chirp-rate 
    estimation and statistical validation. The local 
    chirp rate is estimated by minimizing the R\'enyi 
    entropy of the observed strain coefficients, while 
    the validity mask is determined through order-wise 
    normalization and maximum-statistic thresholding 
    using reference noise.}
    \label{fig:geometry_selection}
\end{figure}

However, for observed strain data, coefficient power 
concentration may also arise from noise fluctuations, 
and the background entropy distribution may vary across 
fractional orders. To distinguish signal-induced power 
concentration from noise fluctuations, we introduce 
a reference-noise calibration procedure and separate 
local chirp-rate estimation from statistical validation, 
as illustrated in Fig.~\ref{fig:geometry_selection}.

The reference-noise window indices are divided in time 
order into two approximately equal-sized subsets: 
a calibration set $\mathcal{B}_{\mathrm{cal}}$ for 
background normalization and a test set 
$\mathcal{B}_{\mathrm{test}}$ for subsequent threshold 
construction.

For each fractional order $\alpha$, we employ a robust 
standardization approach based on the median and 
interquartile range (IQR) to reduce sensitivity to 
outliers in the background entropy 
distribution~\cite{rousseeuw1991robust,tawalkuli2025preprocessing}.
The corresponding location and scale parameters are 
estimated from the calibration set as
\begin{equation}
    \begin{aligned}
        \mu_\alpha^r &=
        \operatorname*{median}_{b\in\mathcal{B}_{\mathrm{cal}}}
        \left[H_{2,b}^r(\alpha)\right],\\[2pt]
        q_\alpha^r &=
        Q_{0.75}^r(\alpha)-Q_{0.25}^r(\alpha),\\[2pt]
        \widehat{\sigma}_\alpha^r &=
        \frac{q_\alpha^r}{1.349},
    \end{aligned}
    \label{eq:H2-entropy-mu=sigma}
\end{equation}
where $Q_{0.25}^r(\alpha)$ and $Q_{0.75}^r(\alpha)$ 
denote the lower and upper quartiles of the calibration-set 
entropy distribution, respectively. The factor $1.349$ 
converts the interquartile range into a robust estimate 
of the standard deviation under Gaussian conditions.

Using these background estimates, we define the normalized 
geometric statistics as
\begin{equation}
    Z_{b,\alpha}^{d}=
    \frac{\mu_\alpha^r-H_{2,b}^{d}(\alpha)}
    {\widehat{\sigma}_\alpha^r},
    \qquad d\in\{s,r\},
    \label{eq:normal-Z}
\end{equation}
where $b\in\{0,1,\ldots,B-1\}$ for $d=s$, and 
$b\in\mathcal{B}_{\mathrm{test}}$ for $d=r$.
A larger positive value of $Z_{b,\alpha}^{d}$ indicates 
stronger coefficient power concentration relative to 
the noise background at the corresponding fractional order.

To characterize the statistical significance of coefficient 
power concentration across the candidate fractional orders, 
we determine the maximum normalized geometric statistic 
for each window of both the observed strain and 
reference noise:
\begin{equation}
    \begin{aligned}
        Z_{b,\max}^s &=
        \max_{\alpha\in\mathcal{A}}Z_{b,\alpha}^s,\\[2pt]
        Z_{b,\max}^r &=
        \max_{\alpha\in\mathcal{A}}Z_{b,\alpha}^r,
        \quad b\in\mathcal{B}_{\mathrm{test}}.
    \end{aligned}
    \label{eq:maximum-Z}
\end{equation}

The distribution of the reference-noise maxima provides 
an empirical approximation to the null distribution 
under $\mathcal{H}_0$. Based on this distribution, 
we define the geometric-selection threshold as
\begin{equation}
    Z_{\mathrm{th}}=
    \widehat{Q}_{1-p_{\mathrm{geo}}}^{Z,r}
    \left(
        \left\{Z_{b,\max}^r\right\}_{b\in\mathcal{B}_{\mathrm{test}}}
    \right),
    \label{eq:compute-Z-th}
\end{equation}
where $\widehat{Q}^{Z,r}$ denotes the empirical quantile 
operator applied to the reference-noise maximum statistics, 
and $p_{\mathrm{geo}}$ is the nominal window-level 
probability of geometric selection under $\mathcal{H}_0$.

The normalized geometric statistic characterizes power 
concentration relative to the noise background rather than 
the intrinsic concentration of the observed coefficients. 
Since the background location and scale parameters may 
vary with the fractional order, maximizing 
$Z_{b,\alpha}^{s}$ does not necessarily coincide with 
minimizing $H_{2,b}^{s}(\alpha)$. We therefore separate 
the estimation of local chirp geometry from its 
statistical validation.

Using the geometric correspondence in 
Eq.~\eqref{eq:alpha_kf}, we define the local chirp-rate 
estimate by directly minimizing the R\'enyi entropy 
of the observed strain coefficients:
\begin{equation}
    \widehat{k}_{f,b}
    =
    k_f\left(
        \underset{\alpha\in\mathcal{A}}{\arg\min}\;
        H_{2,b}^{s}(\alpha)
    \right).
    \label{eq:kf-alpha}
\end{equation}
This estimate characterizes the local chirp geometry 
associated with the most concentrated fractional-domain 
representation within the prescribed search space.

By comparing the observed maximum statistic 
$Z_{b,\max}^s$ with $Z_{\mathrm{th}}$, we define 
the geometric validity mask as
\begin{equation}
    \mathrm{mask}_b=
    \begin{cases}
        1, & Z_{b,\max}^s\geq Z_{\mathrm{th}},\\
        0, & Z_{b,\max}^s<Z_{\mathrm{th}}.
    \end{cases}
    \label{eq:mask-1}
\end{equation}
The mask determines whether statistically significant 
coefficient power concentration exists within the 
candidate fractional orders. Reference-noise calibration 
thus governs the adoption of the estimated local geometry 
without altering the chirp-rate estimate itself.

The resulting local chirp-rate estimate $\widehat{k}_{f,b}$ 
and geometric validity mask $\mathrm{mask}_b$ jointly 
provide the inputs for the adaptive unitary dechirp 
transform constructed in Sec.~\ref{sec:frft-unitary}.

\subsection{Adaptive unitary dechirp transform}
\label{sec:frft-unitary}

Based on the local chirp-rate estimate $\widehat{k}_{f,b}$ 
and geometric validity mask $\mathrm{mask}_b$ obtained 
in Eqs.~\eqref{eq:kf-alpha} and~\eqref{eq:mask-1}, 
respectively, we construct an adaptive unitary dechirp 
transform to incorporate the estimated local geometry 
into an energy-preserving and invertible signal representation.

We first define the effective chirp rate as
\begin{equation}
    k_{f,b}^{\mathrm{eff}}=
    \begin{cases}
    \widehat{k}_{f,b},&\mathrm{mask}_b=1,\\
    0,&\mathrm{mask}_b=0.
    \end{cases}
 \label{eq:effective-chirp-rate}
\end{equation}
Thus, the estimated local chirp rate is adopted only 
when the geometric selection criterion is satisfied.
For the $b$-th analysis window, the discrete local 
time coordinate relative to the window center is
\begin{equation}
    \tau_m=\frac{m-(M-1)/2}{f_s},
    \qquad m=0,1,\ldots,M-1.
    \label{eq:local-time-coordinate}
\end{equation}
According to the local quadratic phase structure 
in Eq.~\eqref{eq:local-chirp}, we construct the 
diagonal dechirp operator
\begin{equation}
 \small{
    D_{k_{f,b}^{\mathrm{eff}}}=
    \begin{pmatrix}
    e^{-i\pi k_{f,b}^{\mathrm{eff}}\tau_0^2} & 0 & \cdots & 0 \\
    0 & e^{-i\pi k_{f,b}^{\mathrm{eff}}\tau_1^2} & \cdots & 0 \\
    \vdots & \vdots & \ddots & \vdots \\
    0 & 0 & \cdots & e^{-i\pi k_{f,b}^{\mathrm{eff}}\tau_{M-1}^2}
    \end{pmatrix},
    }
 \label{eq: Dechirp-matrix}
\end{equation}
where $D_{k_{f,b}^{\mathrm{eff}}}\in\mathbb{C}^{M\times M}$.
Let $F\in\mathbb{C}^{M\times M}$ denote the normalized 
discrete Fourier transform (DFT) matrix, whose elements are
\begin{equation}
    F_{km}=
    \frac{1}{\sqrt{M}}
    \exp\left(-i\frac{2\pi km}{M}\right),
    \quad k,m=0,1,\ldots,M-1.
    \label{eq:normalized-dft}
\end{equation}

Combining the dechirp operator with the normalized DFT, 
we define the adaptive dechirp transform as
\begin{equation}
    U_{k_{f,b}^{\mathrm{eff}}}
    =
    FD_{k_{f,b}^{\mathrm{eff}}}.
    \label{eq:unitary-dechirp}
\end{equation}
When $k_{f,b}^{\mathrm{eff}}=0$, the dechirp operator 
reduces to the identity matrix, and the adaptive 
transform recovers the conventional DFT.

For any fixed effective chirp rate, all diagonal 
entries of $D_{k_{f,b}^{\mathrm{eff}}}$ have unit modulus. 
Together with the unitarity of the normalized DFT,
\begin{equation}
    D_{k_{f,b}^{\mathrm{eff}}}^{\dagger}
    D_{k_{f,b}^{\mathrm{eff}}}
    =F^\dagger F=I,
    \label{eq:dechirp-unitarity}
\end{equation}
we obtain
\begin{equation}
    U_{k_{f,b}^{\mathrm{eff}}}^{\dagger}
    U_{k_{f,b}^{\mathrm{eff}}}
    =
    D_{k_{f,b}^{\mathrm{eff}}}^{\dagger}
    F^\dagger F
    D_{k_{f,b}^{\mathrm{eff}}}
    =I.
    \label{eq:unitarity-proof}
\end{equation}
Thus, the constructed transform is strictly unitary 
for each fixed effective chirp rate.

The same operator is applied to the observed strain 
and reference-noise windows:
\begin{equation}
    Y_b^d
    =
    U_{k_{f,b}^{\mathrm{eff}}}x_b^d,
    \qquad d\in\{s,r\},
    \label{eq:dechirp-coefficients}
\end{equation}
where $Y_b^d\in\mathbb{C}^{M}$, and its $k$-th complex 
coefficient is denoted by $Y_{b,k}^d$.

By Eq.~\eqref{eq:unitarity-proof}, the transform 
satisfies the energy-conservation relation
\begin{equation}
    \|Y_b^d\|_2^2=\|x_b^d\|_2^2,
    \qquad d\in\{s,r\},
    \label{eq:energy-conservation}
\end{equation}
and admits an exact inverse transform
\begin{equation}
    x_b^d=
    U_{k_{f,b}^{\mathrm{eff}}}^{\dagger}Y_b^d,
    \qquad d\in\{s,r\}.
    \label{eq:inverse-unitary}
\end{equation}
using the same effective chirp rate.

The numerical accuracy of these properties is 
verified in Sec.~\ref{sec:unitary_validation}. The resulting fractional-domain 
coefficients serve as the basis for noise calibration, 
window triggering and sparse coefficient selection
in the following section.

\subsection{Window triggering and sparse coefficient selection}
\label{sec:noise-detection}

The adaptive unitary dechirp transform constructed in 
Sec.~\ref{sec:frft-unitary} promotes the power concentration of locally 
matched chirp components while preserving the total 
energy of each analysis window, as established in 
Eq.~\eqref{eq:energy-conservation}. To exploit this 
concentration property, we construct a window-trigger statistic
using noise-calibrated sparse coefficient selection, which also supplies
the coefficients for waveform reconstruction.

Returning to the statistical hypotheses in 
Eq.~\eqref{eq:hypotheses}, we formulate the detection 
problem in the adaptive transform domain. For a fixed 
transform, we adopt an idealized noise model in which 
the fractional-domain noise coefficients are approximated 
as independent circularly symmetric complex Gaussian 
variables. The corresponding hypotheses are
\begin{equation}
    \begin{aligned}
        \mathcal{H}_0 &: Y_{b,k}^s=\eta_{b,k},\\[2pt]
        \mathcal{H}_1 &: Y_{b,k}^s=a_{b,k}+\eta_{b,k},
    \end{aligned}
    \label{eq:detection-H0-H1}
\end{equation}
where $\eta_{b,k}\sim\mathcal{CN}(0,\nu_b)$, 
$\nu_b$ denotes the noise coefficient power scale, 
and $a_{b,k}$ is the unknown signal coefficient.

Unlike matched filtering, FDF does not prescribe 
the signal coefficients through a waveform template. 
Maximizing the log-likelihood ratio over the unknown 
complex coefficients yields the unconstrained generalized 
likelihood-ratio test (GLRT) statistic
\begin{equation}
    T_b^{(0)}
    =
    \frac{1}{\nu_b}
    \sum_{k=0}^{M-1}|Y_{b,k}^s|^2
    =
    \frac{\|x_b^s\|_2^2}{\nu_b}.
    \label{eq:rho-1}
\end{equation}
The last equality follows from the energy-conservation 
property in Eq.~\eqref{eq:energy-conservation}.
Thus, for a fixed noise scale, the unconstrained GLRT 
depends only on the total window energy and cannot 
distinguish different coefficient power distributions 
with the same energy.

To exploit the power concentration induced by adaptive
dechirping, we assume that the potential signal can be
represented by a subset of fractional-domain coefficients.
Let $\mathcal{S}\subseteq\{0,\ldots,M-1\}$ denote the
unknown coefficient support set, whose elements specify
the indices of coefficients attributed to the signal.
To favor a compact representation and suppress the
inclusion of noise-dominated coefficients, we introduce
a sparsity penalty into the GLRT objective:
\begin{equation}
    T_b=
    \max_{\mathcal{S}\subseteq\{0,\ldots,M-1\}}
    \left[
        \frac{1}{\widehat{\nu}_b}
        \sum_{k\in\mathcal{S}}|Y_{b,k}^s|^2
        -q_b|\mathcal{S}|
    \right],
    \label{eq:rho-3}
\end{equation}
where $\widehat{\nu}_b$ is the estimated noise power scale,
$|\mathcal{S}|$ is the number of retained coefficients,
and $q_b>0$ is the penalty weight for each retained coefficient.

Since the contribution of each coefficient can be 
optimized independently, the penalized statistic reduces to
\begin{equation}
    T_b=
    \sum_{k=0}^{M-1}
    \left(
        \frac{|Y_{b,k}^s|^2}{\widehat{\nu}_b}
        -q_b
    \right)_+,
    \label{eq:penalized-GLRT}
\end{equation}
where $(z)_+=\max(z,0)$.
To determine the noise power scale $\widehat{\nu}_b$
and penalty weight $q_b$, we consider the statistical
properties of the reference-noise coefficients.
Under an idealized model of independent circularly
symmetric complex Gaussian coefficients,
\begin{equation}
    Y_{b,k}^r\sim\mathcal{CN}(0,\nu_b),
    \qquad k=0,1,\ldots,M-1,
    \label{eq:H0-Gaussian}
\end{equation}
where $\nu_b=\mathbb{E}[|Y_{b,k}^r|^2]$ denotes
the mean noise coefficient power.

For a circularly symmetric complex Gaussian variable,
the real and imaginary components are independent
Gaussian variables with variance $\nu_b/2$.
Consequently, the normalized squared magnitude satisfies
$2|Y_{b,k}^r|^2/\nu_b\sim\chi_2^2$.
The coefficient power $P_{b,k}^r=|Y_{b,k}^r|^2$
therefore follows an exponential distribution
with mean $\nu_b$~\cite{goodman2015statistical}:
\begin{equation}
    P_{b,k}^r\sim\operatorname{Exp}(\nu_b),
    \qquad
    F_{P,b}^r(z)=1-e^{-z/\nu_b},
    \label{eq:exp-distribution}
\end{equation}
where $F_{P,b}^r(z)$ denotes the cumulative
distribution function for $z\geq0$.

Since the median of this distribution satisfies
$F_{P,b}^r(\nu_b\ln2)=1/2$, we estimate
the noise power scale from the sample median:
\begin{equation}
    \widehat{\nu}_b=
    \frac{
        \operatorname*{median}_{k}|Y_{b,k}^r|^2
    }{\ln 2}.
    \label{eq:estimate-nu}
\end{equation}

We next define a coefficient power threshold
$\lambda_b^{(0)}$ through the maximum-noise-power
exceedance probability under the idealized
independent-coefficient model~\cite{kay1998detection}:
\begin{equation}
    \Pr\left(
        \max_k P_{b,k}^r\geq\lambda_b^{(0)}
        \mid\mathcal{H}_0
    \right)
    =p_{\mathrm{win}},
    \label{eq:H0-pwin}
\end{equation}
where $p_{\mathrm{win}}$ denotes the nominal
window-level exceedance probability.

Under the independence assumption, the probability
that all $M$ coefficient powers remain below
$\lambda_b^{(0)}$ is the product of their
individual cumulative probabilities. Hence,
\begin{equation}
    \begin{aligned}
    1-p_{\mathrm{win}}
    &=
    \prod_{k=0}^{M-1}
    \Pr\left(
        P_{b,k}^r<\lambda_b^{(0)}
        \mid\mathcal{H}_0
    \right)\\
    &=
    \left(
        1-e^{-\lambda_b^{(0)}/\nu_b}
    \right)^M.
    \end{aligned}
    \label{eq:cumulative distribution}
\end{equation}
Replacing $\nu_b$ with its estimate in 
Eq.~\eqref{eq:estimate-nu}, we define the coefficient 
power threshold as
\begin{equation}
    \lambda_b=
    -\widehat{\nu}_b
    \ln\left[
        1-(1-p_{\mathrm{win}})^{1/M}
    \right].
    \label{eq:estimate-threshold}
\end{equation}

We then set the penalty weight in Eq.~\eqref{eq:rho-3} to
\begin{equation}
    q_b=\frac{\lambda_b}{\widehat{\nu}_b}.
    \label{eq:penalty weight}
\end{equation}
Substituting this expression into
Eq.~\eqref{eq:penalized-GLRT}, we denote the resulting
statistic by $\rho_b\equiv T_b$, yielding
\begin{equation}
    \rho_b=
    \frac{1}{\widehat{\nu}_b}
    \sum_{k=0}^{M-1}
    \left(
        |Y_{b,k}^s|^2-\lambda_b
    \right)_+.
    \label{eq:detection statistic}
\end{equation}
This statistic measures the normalized excess coefficient 
power above the noise threshold, thereby favoring 
concentrated coefficient power distributions rather 
than total window energy alone.

The corresponding optimal coefficient index set 
can be chosen as
\begin{equation}
    \mathcal{S}_b=
    \left\{
        k:|Y_{b,k}^s|^2\geq\lambda_b
    \right\}.
    \label{eq:mask-2}
\end{equation}
Accordingly, we define the retained coefficients as
\begin{equation}
    w_{b,k}=
    \begin{cases}
        Y_{b,k}^s,&k\in\mathcal{S}_b,\\
        0,&\text{otherwise},
    \end{cases}
    \label{eq:select-cofficients}
\end{equation}
and construct the retained coefficient vector
\begin{equation}
    \mathbf{w}_b=
    (w_{b,0},w_{b,1},\ldots,w_{b,M-1})^{\mathrm{T}}
    \in\mathbb{C}^M.
    \label{eq:retained-coeff-vector}
\end{equation}
The complex amplitudes and phases of the retained 
coefficients are preserved for subsequent waveform 
reconstruction.

The analytical power threshold in 
Eq.~\eqref{eq:estimate-threshold} relies on the idealized 
noise model. In practice, the coefficient statistics 
may deviate from this model due to the real-valued 
input, data-dependent transform, and nonideal detector 
noise. We therefore further calibrate the window-level 
detection statistic using the reference noise.

Applying Eq.~\eqref{eq:detection statistic} to the 
reference-noise coefficients with the same noise power 
scale and threshold, we obtain the background statistic
\begin{equation}
    \rho_b^r=
    \frac{1}{\widehat{\nu}_b}
    \sum_{k=0}^{M-1}
    \left(
        |Y_{b,k}^r|^2-\lambda_b
    \right)_+.
    \label{eq:background-statistic}
\end{equation}

Using the background statistics from all reference-noise 
windows, we define the empirical trigger threshold as
\begin{equation}
    \rho_{\mathrm{th}}=
    \widehat{Q}_{1-p_{\mathrm{trigger}}}^{\rho,r}
    \left(
        \{\rho_b^r\}_{b=0}^{B-1}
    \right),
    \label{eq:rho-threshold}
\end{equation}
where $\widehat{Q}^{\rho,r}$ denotes the empirical 
quantile operator applied to the reference-noise detection 
statistics, and $p_{\mathrm{trigger}}$ specifies the 
nominal window-level trigger probability under 
$\mathcal{H}_0$.

The set of trigger-window indices is then defined as
\begin{equation}
    \mathcal{T}=
    \left\{
        b:\rho_b>\rho_{\mathrm{th}}
    \right\}.
    \label{eq:trigger-set}
\end{equation}

The resulting trigger set $\mathcal{T}$, detection 
statistics $\rho_b$, and retained coefficient vectors 
$\mathbf{w}_b$ provide the window-level inputs for 
event construction and waveform reconstruction 
in Sec.~\ref{sec:reconstruction}.

\subsection{Event construction and waveform reconstruction}
\label{sec:reconstruction}

Since a GW transient may extend across multiple analysis 
windows, we combine the window-level detection results 
obtained in Sec.~\ref{sec:noise-detection} to construct 
candidate events and reconstruct their waveforms on 
a common time axis.

For the trigger set $\mathcal{T}$ defined in 
Eq.~\eqref{eq:trigger-set}, each trigger window retains 
its time interval $I_b$, detection statistic $\rho_b$, 
effective chirp rate $k_{f,b}^{\mathrm{eff}}$, and 
coefficient vector $\mathbf{w}_b$.

Using the time intervals defined in Sec.~\ref{sec:preparing}, 
we introduce the temporal distance between any two 
trigger windows $i,j\in\mathcal{T}$ as
\begin{equation}
    d_{ij}=
    \max\left(
        0,\;
        t_j^{\mathrm{start}}-t_i^{\mathrm{end}},\;
        t_i^{\mathrm{start}}-t_j^{\mathrm{end}}
    \right),
    \label{eq:temp-interval-dis}
\end{equation}
where $t_i^{\mathrm{start}}$ and $t_i^{\mathrm{end}}$ 
denote the start and end times of trigger window $i$, 
respectively.

Two trigger windows are considered temporally associated 
if $d_{ij}\leq\tau_t T_w$, where $\tau_t$ is a dimensionless 
temporal-association parameter and $T_w=M/f_s$.
Candidate events are defined as the connected components 
of the trigger windows under this association criterion, 
yielding a set of candidate events 
$\{\mathcal{E}_q\}_{q=1}^{J}$, where 
$\mathcal{E}_q\subseteq\mathcal{T}$ contains the trigger-window 
indices associated with the $q$-th event.

For the single-target analysis considered in this work, 
we select the candidate event containing the largest 
window-level detection statistic for waveform reconstruction:
\begin{equation}
    b^*=\underset{b\in\mathcal{T}}{\arg\max}\;\rho_b,
    \qquad
    \mathcal{E}=\mathcal{E}(b^*),
    \label{eq:b-star}
\end{equation}
where $\mathcal{E}(b^*)$ denotes the candidate event 
containing trigger window $b^*$. If $\mathcal{T}=\varnothing$, 
no candidate event is constructed.

For each trigger window $b\in\mathcal{E}$, we apply 
the inverse unitary transform established in 
Eq.~\eqref{eq:inverse-unitary} to the retained coefficient 
vector $\mathbf{w}_b$ defined in 
Eq.~\eqref{eq:retained-coeff-vector}:
\begin{equation}
    \widetilde{\mathbf{h}}_b
    =
    U_{k_{f,b}^{\mathrm{eff}}}^{\dagger}\mathbf{w}_b
    =
    D_{k_{f,b}^{\mathrm{eff}}}^{\dagger}
    F^{\dagger}\mathbf{w}_b,
    \label{eq:complex-local-rec}
\end{equation}
where $\widetilde{\mathbf{h}}_b\in\mathbb{C}^M$.

Since the detector strain is real-valued, we obtain 
the local reconstructed waveform by taking the real 
part of the inverse-transformed sequence:
\begin{equation}
    \widehat{\mathbf{h}}_b
    =
    \operatorname{Re}\left[\widetilde{\mathbf{h}}_b\right],
    \qquad
    \widehat{\mathbf{h}}_b\in\mathbb{R}^M.
    \label{eq:real-local-rec}
\end{equation}

To synthesize the local reconstructed waveforms into 
an event-level waveform, we employ weighted overlap-add 
(WOLA) synthesis using the window positions defined 
in Sec.~\ref{sec:preparing}.

Let $g[m]\geq0$ be a synthesis weighting window of length 
$M$. For the selected event $\mathcal{E}$, the reconstructed 
waveform is given by
\begin{equation}
    \widehat{h}_{\mathrm{event}}[n]
    =
    \frac{
        \displaystyle\sum_{b\in\mathcal{E}}
        g[n-s_b]\,\widehat{h}_b[n-s_b]
    }{
        \displaystyle\sum_{b\in\mathcal{E}}
        g[n-s_b]
    },
    \label{eq:h-event}
\end{equation}
where $s_b=bS$ is the window start sample index, and 
$\widehat{h}_b[m]$ denotes the $m$-th component of 
$\widehat{\mathbf{h}}_b$. Both $g[m]$ and $\widehat{h}_b[m]$ 
are defined to be zero outside their window supports. 
The reconstruction is set to zero wherever the denominator 
vanishes.

In this work, we adopt a Tukey window as the synthesis 
weighting function, with a shape parameter
\begin{equation}
    \beta=\min(2r_{\mathrm{ov}},1),
    \qquad
    r_{\mathrm{ov}}=1-\frac{S}{M},
    \label{eq:synthesis-window}
\end{equation}
where $r_{\mathrm{ov}}$ denotes the overlap ratio between 
adjacent analysis windows. The denominator in
Eq.~\eqref{eq:h-event} normalizes the synthesis weights in overlapping
regions. The local reconstructions retain the analysis taper.

The final reconstructed sequence 
$\widehat{h}_{\mathrm{event}}[n]$, with 
$n=0,1,\ldots,N-1$, constitutes the event-level output 
of FDF in the whitened strain domain.

In the following sections, we assess the transform, chirp-rate
estimation, and waveform reconstruction using simulated signals and
gravitational-wave detector data.

\section{Numerical Validation and Method Characterization}
\label{sec:numerical_validation}

\subsection{Numerical Validation of the Unitary Transform}
\label{sec:unitary_validation}

To verify the energy conservation and invertibility of the 
adaptive unitary dechirp operator constructed in 
Sec.~\ref{sec:frft-unitary} under finite-precision computation, 
we define the relative energy-conservation error and the 
relative inverse-transform error for the $b$-th analysis 
window as
\begin{equation}
    \epsilon_{E,b} =
    \frac{\left|\|Y_b\|_2^2-\|x_b\|_2^2\right|}
    {\|x_b\|_2^2},
    \qquad
    \epsilon_{R,b} =
    \frac{\|U_{k_{f,b}^{\mathrm{eff}}}^{\dagger}Y_b-x_b\|_2}
    {\|x_b\|_2}.
\end{equation}
where $Y_b=U_{k_{f,b}^{\mathrm{eff}}}x_b$. The inverse 
transform uses the full complex coefficients without sparse 
thresholding to exclude information loss due to coefficient 
selection.

We generate nonspinning, equal-mass BBH 
signals ($m_1=m_2=5M_\odot$) using the \texttt{IMRPhenomD} waveform 
model and inject them into Gaussian noise colored by the 
Advanced LIGO design PSD (\texttt{aLIGOZeroDetHighPower}).

The sampling rate is $f_s=4096~\mathrm{Hz}$, the 
original data duration is $160~\mathrm{s}$, and 
the reference coalescence time is $t_c=136~\mathrm{s}$.
After whitening, $16~\mathrm{s}$ is removed from 
each end of the data segment, leaving a 
$128~\mathrm{s}$ analysis segment with a reference 
coalescence time of $120~\mathrm{s}$.

The injection SNR and analysis-window length are 
set to $\rho_{\mathrm{inj}}\in\{0,10,20,30,50,100,500\}$ 
and $M\in\{64,128,256,512,1024,2048\}$, respectively, 
where $\rho_{\mathrm{inj}}=0$ corresponds to the 
noise-only case.
For all tested window lengths, the fractional orders 
are searched over $\alpha\in[0.990,1.121)$ in steps 
of $\Delta\alpha=10^{-3}$.
A window overlap ratio of $50\%$ is adopted, 
and all computations are performed in double precision, 
with the remaining processing parameters held fixed.

\begin{table}[!tb]
    \centering
    \caption{
        Maximum relative numerical errors of the FDF
        unitary dechirp transform for different window
        lengths, evaluated over all tested injection
        SNRs and analysis windows with nonzero input
        energy.
    }
    \label{tab:unitary-error}
    \begin{ruledtabular}
        \begin{tabular}{cccc}
            $M$ & $T_w$ (s)
            & $\max\epsilon_E$
            & $\max\epsilon_R$ \\
            \hline
            64   & 0.015625 & $6.92\times10^{-16}$ & $4.06\times10^{-16}$ \\
            128  & 0.031250 & $7.08\times10^{-16}$ & $3.64\times10^{-16}$ \\
            256  & 0.062500 & $5.45\times10^{-16}$ & $3.30\times10^{-16}$ \\
            512  & 0.125000 & $5.66\times10^{-16}$ & $3.70\times10^{-16}$ \\
            1024 & 0.250000 & $4.44\times10^{-16}$ & $3.92\times10^{-16}$ \\
            2048 & 0.500000 & $4.43\times10^{-16}$ & $3.67\times10^{-16}$ \\
        \end{tabular}
    \end{ruledtabular}
\end{table}

As shown in Table~\ref{tab:unitary-error}, the relative
energy-conservation and inverse-transform errors remain
below $7.1\times10^{-16}$ and $4.1\times10^{-16}$,
respectively, for all tested configurations.
Both errors are at the level of double-precision
floating-point round-off, with no appreciable growth
as the window length increases.
These results agree with the theoretical unitarity
established in Sec.~II~C, verifying the numerical
analysis--synthesis consistency of the adaptive
dechirp transform under the full-coefficient condition.

\subsection{Local Chirp-Rate Estimation}
\label{sec:chirp_rate_estimation}

To verify the ability of the FrFT to characterize local 
frequency evolution, we first consider a linear chirp 
signal with a known chirp rate,
\begin{equation}
    h(t)=A\cos\left(
        2\pi f_0t+\pi k_f^{\mathrm{th}}t^2
    \right),
    \label{eq:linear-chirp}
\end{equation}
where $A=1$, $f_0=200~\mathrm{Hz}$, and 
$k_f^{\mathrm{th}}\in
\{0,50,100,200,300,400,500,600\}~\mathrm{Hz/s}$.
The sampling rate and window length are fixed at 
$f_s=4096~\mathrm{Hz}$ and $M=2048$, respectively,
with the fractional orders searched over
$\alpha\in[1.00,1.05)$ in steps of 
$\Delta\alpha=10^{-3}$.

Independent Gaussian white noise is added to the signal, 
and 200 Monte Carlo realizations are performed for each 
parameter set. Here, the SNR is defined as the ratio of 
the signal RMS to the noise standard deviation, rather 
than the optimal matched-filter (MF) SNR adopted in the 
subsequent GW injection experiments. The chirp rate is 
estimated using Eq.~\eqref{eq:kf-alpha}, without applying 
the statistical validity mask.

As shown in Table~\ref{tab:linear-chirp-estimation}, 
the MAE averaged over the tested chirp rates is 
$2.93~\mathrm{Hz/s}$, with a maximum MAE of 
$5.93~\mathrm{Hz/s}$, both below the chirp-rate spacing 
of the search grid. Further tests show that, for 
$\mathrm{SNR}\geq5$, the estimates select the same 
grid point across all 200 noise realizations for each 
tested chirp rate. At $\mathrm{SNR}=2$, fluctuations 
appear in individual estimates, whereas the noise-only 
case exhibits pronounced randomness.

\begin{table}[htbp]
    \caption{Chirp-rate estimates for linear chirps at 
    $\mathrm{SNR}=10$. The estimates are averaged over 
    200 independent noise realizations for each parameter 
    set, and MAE denotes the mean absolute error.}
    \label{tab:linear-chirp-estimation}
    \begin{ruledtabular}
        \begin{tabular}{rrr}
            $k_f^{\mathrm{th}}$ (Hz/s) &
            $\widehat{k}_f$ (Hz/s) &
            MAE (Hz/s) \\
            \colrule
            0   & 0.000   & 0.000 \\
            50  & 51.473  & 1.473 \\
            100 & 102.949 & 2.949 \\
            200 & 205.931 & 5.931 \\
            300 & 296.092 & 3.908 \\
            400 & 399.222 & 0.778 \\
            500 & 502.479 & 2.479 \\
            600 & 605.895 & 5.895 \\
        \end{tabular}
    \end{ruledtabular}
\end{table}

Having verified the geometric estimate for linear chirps,
we further examine its applicability to nonlinear frequency
evolution using the same nonspinning, equal-mass BBH
waveform model and noise PSD as in
Sec.~\ref{sec:unitary_validation}, with component masses
$m_1=m_2=5\,M_\odot$.
At leading post-Newtonian order, the inspiral chirp rate
scales as $k_f\propto\mathcal{M}_c^{5/3}f^{11/3}$,
where $\mathcal{M}_c$ is the chirp mass~\cite{gw150914-basic-physics}.
Motivated by the increasing chirp rate of the BBH inspiral,
we prescribe a search range of $[-25,310)~\mathrm{Hz/s}$
with a spacing of $2.5~\mathrm{Hz/s}$.
For $M=1024$ ($T_w=0.25~\mathrm{s}$), this corresponds
to fractional orders of approximately
$\alpha\in[0.9990,1.0120)$ according to
Eq.~\eqref{eq:alpha_kf}.
The injection SNRs are
$\rho_{\mathrm{inj}}\in\{10,20,40,80\}$,
with a nominal window overlap ratio of $0.90$
and $p_{\mathrm{geo}}=0.005$.

Two reference curves are constructed to distinguish
intrinsic estimation limitations from noise-induced
deviations. The physical reference is obtained by
quadratically fitting the unwrapped analytic phase
of the noise-free waveform before whitening:
\begin{equation}
    \phi_b(\tau)\simeq
    c_{0,b}+c_{1,b}\tau+c_{2,b}\tau^2,
    \qquad
    k_{f,b}^{\mathrm{ref}}=\frac{c_{2,b}}{\pi}.
    \label{eq:phase-derived-kf}
\end{equation}
Only windows lying entirely before coalescence and
satisfying the amplitude criterion are included.
The noise-free FrFT reference is obtained using the
same preprocessing and geometric search grid,
but without geometric validity masking.

\begin{figure}[!tb]
    \centering
    \includegraphics[width=\columnwidth]
    {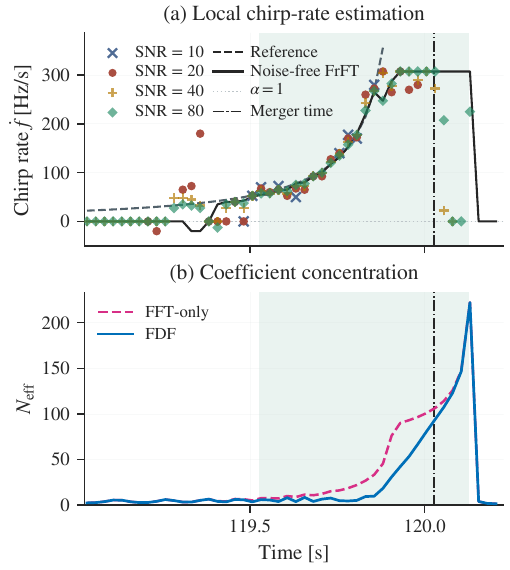}
    \caption{Local chirp-rate estimation and coefficient
    concentration for a simulated equal-mass BBH.
    (a) Geometrically valid estimates at injection SNRs
    of 10, 20, 40, and 80, compared with the phase-derived
    reference (dashed) and noise-free FrFT estimate (solid).
    (b) Effective coefficient number $N_{\mathrm{eff}}$
    for FFT-only and FDF applied to the noise-free waveform.
    The shaded region highlights a late-inspiral interval,
    and the vertical dash-dotted lines mark coalescence.
    Both panels use $M=1024$ and $p_{\mathrm{geo}}=0.005$.}
    \label{fig:bbh-chirp-rate}
\end{figure}

As shown in Fig.~\ref{fig:bbh-chirp-rate}(a),
the retained estimates follow the accelerating
frequency evolution during the late inspiral.
As the injection SNR decreases, fewer windows satisfy
the geometric validity criterion in
Eq.~\eqref{eq:mask-1}.
Noise-induced fluctuations in coefficient concentration
also perturb the selected fractional orders, producing
scattered deviations from the noise-free FrFT estimate.
The near-zero estimates at earlier times and the
saturation near coalescence reflect the limitations
of the finite window length and prescribed search range.
Nevertheless, the estimator captures the pronounced
local chirp structure across the considered SNRs.

\subsection{Contribution of Adaptive Chirp Geometry}
\label{sec:geometry_ablation}

Having established the numerical consistency of the
unitary transform and the local chirp-rate estimation
capability of the FrFT, we now examine how adaptive
chirp geometry contributes to coefficient concentration
and waveform reconstruction. Throughout this section,
FDF is compared with its Fourier limit ($\alpha=1$),
with all other analysis settings kept identical.

\subsubsection{Coefficient concentration}
\label{sec:coefficient_concentration}

We first consider the noise-free BBH waveform introduced
in Sec.~\ref{sec:chirp_rate_estimation}, using the same
analysis parameters. To isolate the contribution of
adaptive geometry, the comparison is performed using
the full transform coefficients before sparse
coefficient selection.

For each analysis window, the normalized coefficient
power is defined as
\begin{equation}
    p_{b,k}=
    \frac{|Y_{b,k}|^2}
    {\displaystyle\sum_{j=0}^{M-1}|Y_{b,j}|^2}.
    \label{eq:unitary-normalized-power}
\end{equation}
Following the interpretation of the second-order
R\'enyi entropy in Sec.~\ref{sec:frft-geometry},
we define the effective number of contributing
coefficients as
\begin{equation}
    N_{\mathrm{eff},b}
    =
    \left(
        \sum_{k=0}^{M-1}p_{b,k}^2
    \right)^{-1}.
    \label{eq:effective-coefficients}
\end{equation}
A smaller $N_{\mathrm{eff},b}$ indicates that the
same window energy is distributed over fewer
effective coefficients.

As shown in Fig.~\ref{fig:bbh-chirp-rate}(b),
the two configurations yield comparable coefficient
concentration at earlier times, when the local
frequency evolution is relatively weak.
As the chirp rate increases, the signal power becomes
progressively dispersed in the conventional Fourier
domain, resulting in an increase in $N_{\mathrm{eff},b}$.

\begin{figure}[!tb]
    \centering
    \includegraphics[width=\columnwidth]
    {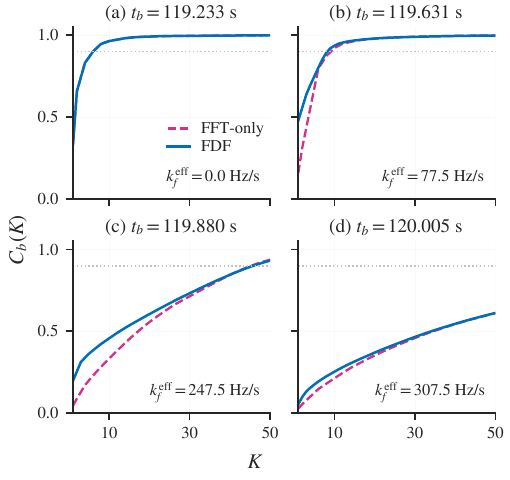}
    \caption{Cumulative coefficient power concentration
    $C_b(K)$ for $\alpha=1$ and FDF at four representative
    analysis windows. The window center time and effective
    chirp rate are indicated in each panel.
    The horizontal dotted line marks a retained
    energy fraction of $0.9$.}
    \label{fig:topk-concentration}
\end{figure}

Within the pre-coalescence portion of the shaded
region, the increasingly pronounced chirp structure
favors the selection of nonzero chirp rates.
Once the geometric validity criterion is satisfied,
the adaptive dechirp operator compensates for the
local quadratic phase and reduces the frequency
variation within each window.
Consequently, the signal power is concentrated
into fewer coefficients than in the $\alpha=1$
representation.
The difference between the two curves illustrates
the contribution of adaptive geometry independently
of noise contamination and sparse thresholding.

To further characterize the sparse representation,
we arrange the normalized coefficient powers in
descending order,
$p_{b,(1)}\geq p_{b,(2)}\geq\cdots\geq p_{b,(M)}$,
and define the cumulative power concentration as
\begin{equation}
    C_b(K)=
    \sum_{j=1}^{K}p_{b,(j)},
    \qquad 1\leq K\leq M.
    \label{eq:cumulative-power-concentration}
\end{equation}
This quantity measures the fraction of the total
window energy retained by the $K$ most energetic
coefficients.

Figure~\ref{fig:topk-concentration} compares the
cumulative power concentration at four representative
analysis windows.
When $k_{f,b}^{\mathrm{eff}}=0$, the two representations
coincide. For nonzero effective chirp rates, FDF retains
a larger fraction of signal energy using the same
number of coefficients in the illustrated windows.
Equivalently, fewer coefficients are required to
retain a prescribed energy fraction.

Since the adaptive transform preserves the total
window energy, this improvement arises from the
redistribution of coefficient power rather than
an amplification of the signal.
Such concentration is particularly relevant to
the sparse coefficient selection developed in
Sec.~\ref{sec:noise-detection}, where weak coefficients
are suppressed according to the noise-calibrated
threshold.

\subsubsection{Scale-dependent reconstruction}
\label{sec:scale_dependent_reconstruction}

Having demonstrated the contribution of adaptive
geometry to coefficient concentration, we next
investigate whether this improvement translates
into waveform reconstruction gains in noise.
The comparison is performed across different BBH
masses, injected SNRs, and analysis window lengths.

We generate equal-mass, nonspinning BBH waveforms
using \texttt{IMRPhenomD}, with component masses
and optimal injected SNRs taken from
\begin{align}
    m_1=m_2 &\in \{5,10,15,20,25,30,\nonumber\\
            &\qquad 40,50,60,80,100\}M_\odot,\\
    \rho_{\mathrm{inj}} &\in
    \{5,10,15,20,25,30,40,50\}.
\end{align}
All 88 injections share the same noise realization
and reference noise segment.

To examine the scale dependence of adaptive geometry,
we adopt two analysis window lengths, $M=256$ and
$M=1024$. Unlike the preceding concentration experiment,
here we use a common fractional-order search grid,
\begin{equation}
    \mathcal{A}=\{0.990,0.991,\ldots,1.120\},
 \label{eq:alpha-grid}
\end{equation}
without prior knowledge of the injected chirp rates.
According to Eq.~\eqref{eq:alpha_kf}, the same
fractional-order grid corresponds to different
physical chirp-rate ranges at different window
lengths.

The nominal window overlap is set to $90\%$,
with $p_{\mathrm{geo}}=0.005$, $p_{\mathrm{win}}=0.1$,
$p_{\mathrm{trigger}}=0.01$, and $\tau_t=4.0$.

To quantify waveform reconstruction accuracy,
we define the overlap between the whitened injected
waveform $\mathbf{h}_{\mathrm{true}}$ and reconstructed
waveform $\mathbf{h}_{\mathrm{rec}}$ as
\begin{equation}
    \mathcal{O}
    =
    \frac{
        \langle
        \mathbf{h}_{\mathrm{true}},
        \mathbf{h}_{\mathrm{rec}}
        \rangle
    }{
        \|\mathbf{h}_{\mathrm{true}}\|_2
        \|\mathbf{h}_{\mathrm{rec}}\|_2
    },
    \label{eq:reconstruction-overlap}
\end{equation}
where $\langle\cdot,\cdot\rangle$ denotes the Euclidean
inner product in the whitened time domain.
We set $\mathcal{O}=0$ when the reconstructed
waveform has zero norm.
The reconstruction gain associated with adaptive
geometry is defined as
\begin{equation}
    \Delta\mathcal{O}
    =
    \mathcal{O}_{\mathrm{FDF}}
    -
    \mathcal{O}_{\mathrm{FFT}}.
    \label{eq:reconstruction-gain}
\end{equation}

\begin{figure*}[!tb]
    \centering
    \includegraphics[width=\textwidth]
    {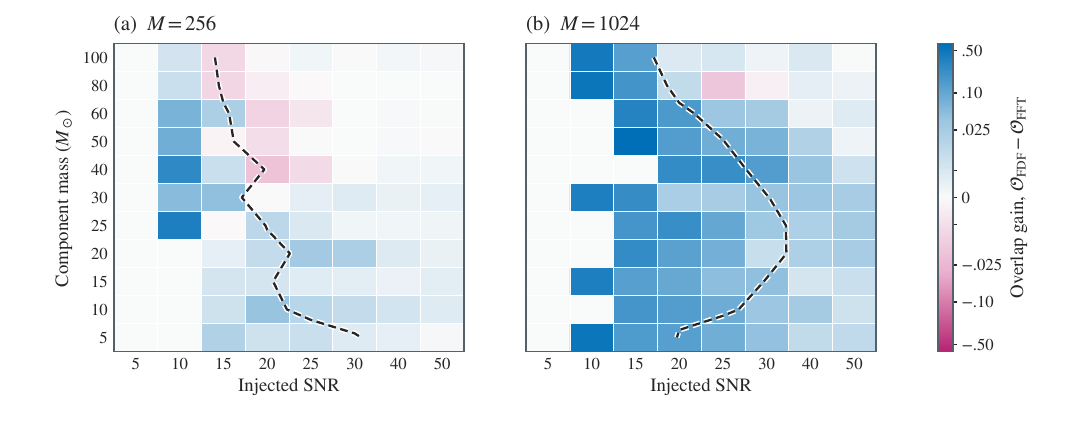}
    \caption{Paired reconstruction overlap gain
    $\Delta\mathcal{O}=\mathcal{O}_{\mathrm{FDF}}-\mathcal{O}_{\mathrm{FFT}}$
    over the full analysis segment for (a) $M=256$ and
    (b) $M=1024$. Each panel shows the same 88 equal-mass,
    nonspinning BBH injections in a single shared science
    and reference noise pair. The color scale is shared,
    and the dashed contours mark the absolute FDF overlap
    $\mathcal{O}_{\mathrm{FDF}}=0.8$, interpolated between
    the plotted grid points.}
    \label{fig:mass-snr-multiscale}
\end{figure*}

In this noise realization, the mean paired gain in
Fig.~\ref{fig:mass-snr-multiscale} is $0.014$ for $M=256$
and $0.084$ for $M=1024$. The mean absolute FDF overlap is
$0.691$ for $M=256$ and $0.619$ for $M=1024$. The shorter
window yields higher absolute FDF overlap at 64 of the
88 matched mass--SNR points, treating absolute differences of at most $10^{-12}$ as ties. Thus relative gain and
absolute reconstruction quality favor different scales
in this grid. The two scales also differ in physical
chirp-rate coverage and in the physical association
gap $\tau_t T_w$. A controlled comparison below holds
both quantities fixed.

\subsubsection{Representative waveform reconstruction}
\label{sec:representative_reconstruction}

To examine how the reconstruction gains manifest
in the time domain, we consider two representative
BBH systems: a higher-mass system with
$m_1=m_2=40M_\odot$ analyzed using $M=256$,
and a lower-mass system with $m_1=m_2=5M_\odot$
analyzed using $M=1024$.
For both systems, the injected SNRs are set to
$\rho_{\mathrm{inj}}\in\{20,30,40\}$,
with the remaining experimental settings unchanged.

\begin{figure*}[!tb]
    \centering
    \includegraphics[width=\textwidth]
    {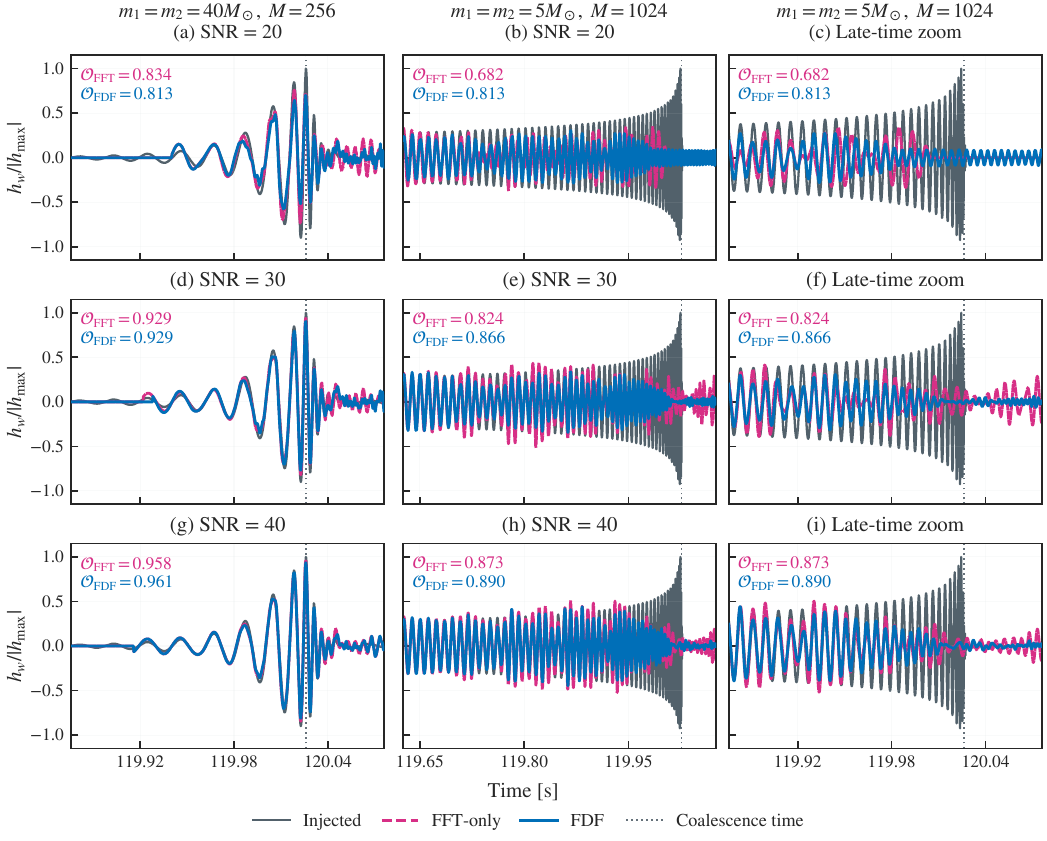}
    \caption{Representative waveform reconstructions
    at injected SNRs of 20, 30, and 40 (top to bottom).
    The left column shows the $40+40\,M_\odot$ BBH
    with $M=256$, while the middle and right columns
    show the $5+5\,M_\odot$ BBH with $M=1024$
    and the corresponding near-merger enlarged views.
    Gray, magenta, and blue denote the injected waveform,
    $\alpha=1$ reconstruction, and FDF reconstruction,
    respectively.
    Waveforms are normalized by the peak absolute
    amplitude of the whitened injection.
    Vertical dotted lines mark coalescence.
    Overlaps are evaluated over the full analysis segment.}
    \label{fig:representative-reconstruction}
\end{figure*}

As shown in the left column of
Fig.~\ref{fig:representative-reconstruction},
both configurations recover comparable amplitude
and phase structures for the higher-mass BBH
at $M=256$.
At $\rho_{\mathrm{inj}}=40$, the reconstruction
overlaps reach $0.958$ and $0.961$, respectively.
This agreement is consistent with the limited
reconstruction gains observed at the shorter
analysis scale in
Fig.~\ref{fig:mass-snr-multiscale}.

For the lower-mass BBH at $M=1024$, adaptive
geometry improves the reconstruction overlap
at all three tested SNRs.
In particular, at $\rho_{\mathrm{inj}}=20$,
the overlap increases from $0.682$ to $0.813$.
The improvement is visible in the enlarged views,
where FDF recovers the phase evolution more accurately
over portions of the inspiral.
Nevertheless, the reconstructed amplitude remains
substantially underestimated near coalescence.

Higher-order phase evolution may contribute to this limitation.
The local phase expansion is
\begin{equation}
    \begin{aligned}
        \phi(t_b+\tau)
        ={}&\phi_b+2\pi f_b\tau+\pi k_{f,b}\tau^2
        +\frac{\pi}{3}\dot{k}_{f,b}\tau^3
        +\mathcal{O}(\tau^4).
    \end{aligned}
    \label{eq:higher-order-phase-expansion}
\end{equation}
While the adaptive dechirp operator compensates
for the quadratic phase term, higher-order phase
variations remain uncompensated.
Their contribution becomes increasingly significant
as the chirp rate changes rapidly near coalescence,
particularly at longer analysis scales.

Furthermore, rapid amplitude evolution can disperse
coefficient power even after phase compensation.
The resulting weak coefficients are susceptible
to suppression during sparse selection, leading
to losses in the reconstructed amplitude envelope.
These effects are consistent with the increasing
$N_{\mathrm{eff},b}$ near coalescence observed in
Fig.~\ref{fig:bbh-chirp-rate}(b).

\subsubsection{Controlled scale comparison and noise dependence}
\label{sec:controlled_scale_comparison}

We repeated the paired comparison at $m_1=m_2=5M_\odot$
and $40M_\odot$, and at injected SNRs of 10, 20, and 40.
For both window lengths we used the same 131 physical
chirp-rate trials, spanning approximately $-257$ to
$3125~\mathrm{Hz\,s^{-1}}$. These are the rates associated
with the archived $M=1024$ grid. We mapped them to
fractional orders separately for each window length
using Eq.~\eqref{eq:alpha_kf}. The FFT-only configuration
retained $\alpha=1$. We fixed the edge-to-edge association
gap to $0.25~\mathrm{s}$ and evaluated the chosen event
over $[t_c-8~\mathrm{s},t_c+0.25~\mathrm{s})$.
Over this interval, the normalized waveform error is
$\|\mathbf{h}_{\mathrm{rec}}-\mathbf{h}_{\mathrm{true}}\|_2/
\|\mathbf{h}_{\mathrm{true}}\|_2$. To assess common time coverage,
we divide the injected whitened energy in the intersection
of the two selected window supports within the scoring interval by
the total injected whitened energy in that interval.
Event selection used the full $128~\mathrm{s}$ analysis segment.
We used one archived pair and three new independent pairs of colored
Gaussian noise streams for the analysis and reference data. The
waveforms and PSD were held fixed across pairs. The two masses and
three SNRs shared the same noise streams within each pair.

At $M=1024$ and an injected SNR of 20, FDF increased overlap
for both masses in each of the three new noise pairs. For $40+40\,M_\odot$, the three
gains were $0.191$, $0.330$, and $0.209$. The gains round to the
same values when overlap is evaluated on the common support, which
contains more than $99.99\%$ of the injected energy in each case.
The normalized waveform error over the full scoring interval also
decreased in each pair. Averaged over the six mass--SNR settings within
each pair, the gain was larger at $M=1024$ than at $M=256$ for the
archived pair and one of the three new pairs. The gain of
$0.513$ for the $5+5\,M_\odot$ injection at SNR 10 in the
archived noise pair did not recur in the new pairs.

For the $40+40\,M_\odot$, SNR-10 short-window case,
we also crossed two physical chirp-rate ranges
($[-300,3100]$ and $[-1000,12500]~\mathrm{Hz\,s^{-1}}$)
with two grid spacings (25 and $100~\mathrm{Hz\,s^{-1}}$),
recalibrating the reference-noise statistic for each
grid. In two new noise pairs, widening the range at
fixed spacing increased overlap by $0.016$--$0.041$.
Changing only the spacing shifted overlap by at most
$0.011$ in absolute value across the three new pairs.
In the remaining pair all four grids selected a noise
event outside the scoring interval. In the archived
noise pair, extending the range moved the selected
event near the injection, increasing overlap while
also increasing the truth-normalized waveform error.
The range comparison changes the number of trials
and captures the effect of the full grid setting.

These tests support waveform improvements at the
tested moderate SNR and illustrate the sensitivity
of event selection near threshold. They motivate
letting the window length and chirp rate vary jointly
with time. Such a search would require calibration
across scales and consistent synthesis at transitions
between window lengths.

Having characterized the contribution of adaptive
chirp geometry through controlled numerical
experiments, we next investigate the statistical
reconstruction performance of FDF through
Monte Carlo simulations.

\section{Monte Carlo Reconstruction Performance}
\label{sec:monte-carlo}

The controlled numerical experiments in Sec.~III
reveal a scale dependence in the contribution of
adaptive chirp geometry to waveform reconstruction.
We now examine whether these observations persist
across different source parameters and noise realizations
through Monte Carlo (MC) injections of BBH and BNS signals.

\subsection{Simulation Setup}
\label{sec:mc-setup}

The experiments use the measured detector noise 
power spectral density (PSD) corresponding to 
GW170817, provided in the file 
\texttt{GW170817\_PSDs.dat}. 
We adopt the H1 PSD to generate stationary colored 
Gaussian noise. This setting preserves the 
frequency-dependent sensitivity of the detector 
while excluding nonstationarity and non-Gaussian 
transient disturbances in real strain data, thereby 
providing a controlled noise background for 
evaluating waveform reconstruction performance.

For each signal class, we randomly generate 
$N_{\mathrm{MC}}=200$ sets of source parameters 
and an independent noise realization for each set. 
All samples share a reference noise stream generated 
with a fixed random seed and independent of the 
injection data, which is used for noise-statistical 
calibration.
The amplitude of each injected waveform is then 
rescaled to achieve the target optimal SNRs
\begin{equation}
    \rho_{\mathrm{inj}}
    \in \{10,20,30,40,50,60,80,100\}.
\end{equation}
For each MC sample, the source parameters and 
noise realization remain unchanged across different 
injected SNRs, so that only the signal amplitude 
varies.

For BBH signals, we adopt the 
\texttt{IMRPhenomXPHM} waveform model, which 
incorporates precession and higher-mode contributions.
The component masses are independently drawn 
uniformly from $5$--$100\,M_\odot$ and subsequently 
ordered, while the spin magnitudes are drawn 
uniformly from $[0,0.99]$.

For BNS signals, we adopt the 
\texttt{IMRPhenomPv2\_NRTidal} waveform model.
The component masses are independently drawn 
uniformly from $1.0$--$2.05\,M_\odot$ and subsequently 
ordered.
The spin magnitudes and tidal deformability parameters 
are drawn uniformly from $[0,0.4]$ and $[0,5000]$, 
respectively.

For both signal classes, the spin directions, 
sky positions, and orbital inclinations are sampled 
from isotropic distributions, with the corresponding 
uniform priors for phase parameters.
The luminosity distance follows a volume-uniform 
prior over $100$--$5000~\mathrm{Mpc}$ for BBH 
and $20$--$500~\mathrm{Mpc}$ for BNS.
The waveform amplitude is subsequently rescaled 
to achieve the prescribed injection SNR.

All simulated data have a sampling rate of 
$4096~\mathrm{Hz}$ and a duration of $160~\mathrm{s}$.
The reference coalescence time is set to 
$136~\mathrm{s}$ after the start of the data, 
with a random offset within $\pm0.1~\mathrm{s}$.

Motivated by the scale-dependent reconstruction behavior
observed in Sec.~\ref{sec:geometry_ablation}, we adopt
$M=256$ ($T_w=0.0625~\mathrm{s}$) for BBH signals to
assess the absolute reconstruction capability of FDF
across a broad mass range.
The lower-mass BBH experiments further indicate that
adaptive chirp geometry can be beneficial at longer
analysis scales, where the local frequency evolution
induces appreciable coefficient dispersion in the
Fourier domain.
To examine this regime statistically, we extend the MC
experiments to BNS signals, whose inspiral generally
persists for a longer duration within the detector band,
and adopt $M=2048$ ($T_w=0.5~\mathrm{s}$).
These two configurations provide complementary settings
for evaluating absolute reconstruction performance and
the contribution of adaptive chirp geometry.
The main experimental configurations are summarized in
Table~\ref{tab:mc-config}.

\begin{table}[!t]
    \centering
    \caption{
        Main configurations of the BBH and BNS 
        Monte Carlo injection experiments.
    }
    \label{tab:mc-config}
    \footnotesize
    \setlength{\tabcolsep}{3pt}
    \begin{ruledtabular}
        \begin{tabular}{lcc}
            Parameter & BBH & BNS \\
            \hline
            Detector & H1 & H1 \\
            Waveform model
                & \shortstack{\texttt{IMRPhenom}\\\texttt{XPHM}}
                & \shortstack{\texttt{IMRPhenomPv2}\\\texttt{\_NRTidal}} \\
            Component mass ($M_\odot$)
                & $5$--$100$ & $1.0$--$2.05$ \\
            Spin magnitude
                & $0$--$0.99$ & $0$--$0.4$ \\
            Tidal deformability $\Lambda_{1,2}$
                & N/A & $0$--$5000$ \\
            MC samples
                & 200 & 200 \\
            Sampling rate (Hz)
                & 4096 & 4096 \\
            Data duration (s)
                & 160 & 160 \\
            Min. waveform freq. (Hz)
                & 50 & 30 \\
            SNR cutoff freq. (Hz)
                & 30 & 30 \\
            Window length $M$
                & 256 & 2048 \\
            Window overlap
                & $90\%$ & $90\%$ \\
            FrFT order range
                & $[0.99,1.121)$ & $[1.00,1.05)$ \\
            FrFT order step
                & 0.001 & 0.001 \\
            $p_{\mathrm{geo}}$
                & 0.005 & 0.005 \\
            $p_{\mathrm{win}}$
                & 0.01 & 0.01 \\
            $p_{\mathrm{trigger}}$
                & 0.01 & 0.01 \\
            $\tau_t$
                & 4.0 & 4.0 \\
        \end{tabular}
    \end{ruledtabular}
\end{table}

For each signal class, we compare FDF with its Fourier
limit, obtained by restricting the fractional-order search
set to $\mathcal{A}=\{1\}$.
All other processing steps and hyperparameters remain
unchanged within each configuration.
Both methods process identical injection samples, and
reconstruction performance is evaluated using the
normalized overlap $\mathcal{O}$ defined in
Eq.~\eqref{eq:reconstruction-overlap}.

\subsection{BBH and BNS Reconstruction Performance}
\label{sec:mc-performance}
\label{sec:mc-bbh}
\label{sec:mc-bns}

\begin{figure}[!tb]
    \centering
    \includegraphics[width=\columnwidth]
    {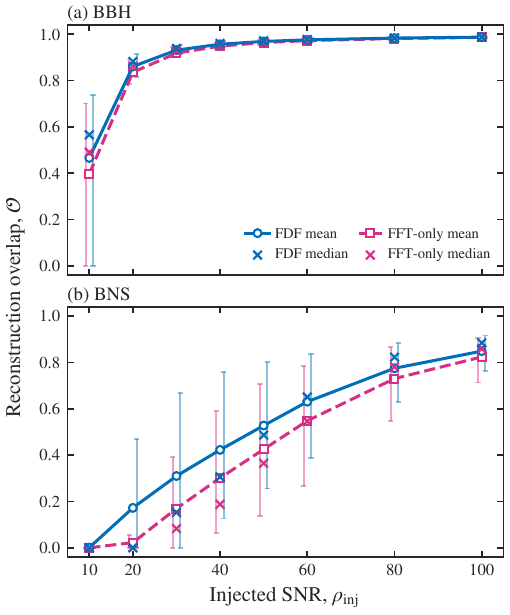}
    \caption{
        MC reconstruction overlaps as a function of injected
        SNR for (a) BBH ($M=256$) and (b) BNS ($M=2048$).
        Blue solid and magenta dashed lines denote the FDF and
        FFT-only sample means, respectively.
        Circles and squares indicate means, crosses indicate
        medians, and vertical bars span the 15th--85th
        percentiles of the overlap distributions.
        The bars are horizontally offset for visibility.
        Each SNR contains $N_{\mathrm{MC}}=200$ paired injections.
    }
    \label{fig:mc-overlap}
    \label{fig:mc-bbh}
    \label{fig:mc-bns}
\end{figure}

Figure~\ref{fig:mc-overlap}(a) shows the BBH reconstruction
performance at the shorter analysis scale.
The mean overlap of FDF increases from $0.4663$ at
$\rho_{\mathrm{inj}}=10$ to $0.8611$ and $0.9317$ at
$\rho_{\mathrm{inj}}=20$ and $30$, respectively, and reaches
$0.9877$ at $\rho_{\mathrm{inj}}=100$.
The corresponding values for the Fourier limit are
$0.3975$, $0.8362$, $0.9184$, and $0.9866$.
At $\rho_{\mathrm{inj}}=10$, the wide percentile intervals
indicate substantial variation in reconstruction quality
across the injection ensemble.
As the SNR increases, both the mean and median overlaps
approach unity, while the dispersion decreases.
At the higher SNRs, the Fourier baseline already achieves high
overlaps, leaving limited room for further improvement in this metric.

The BNS results at the longer analysis scale are shown in
Fig.~\ref{fig:mc-overlap}(b).
Both configurations yield nearly zero mean overlaps at
$\rho_{\mathrm{inj}}=10$, indicating that effective waveform
reconstruction is generally not achieved in this regime.
At $\rho_{\mathrm{inj}}=20$, the mean overlap increases from
$0.0224$ for the Fourier limit to $0.1722$ for FDF, and
at $\rho_{\mathrm{inj}}=30$ it increases from $0.1693$ to
$0.3098$.
Both configurations improve with increasing SNR, reaching
mean overlaps of $0.8238$ and $0.8488$, respectively, at
$\rho_{\mathrm{inj}}=100$.
Compared with the BBH results, the BNS overlaps are lower
and exhibit broader distributions over much of the tested
SNR range, despite the longer analysis window.
This behavior is consistent with the difficulty of retaining
weak signal components distributed over an extended inspiral
through local sparse coefficient selection.

The corresponding sample distributions at individual SNRs
are provided in Appendix~\ref{app:mc-overlap-distributions}.
Although FDF yields higher mean overlaps than its Fourier
limit in both experiments, the magnitude of the improvement
and its statistical uncertainty require a paired analysis.

\subsection{Statistical Contribution of Adaptive Chirp Geometry}
\label{sec:mc-geometry}

Since both configurations process identical source parameters
and noise realizations, we define the reconstruction gain for
the $i$th paired injection as
\begin{equation}
    \Delta\mathcal{O}_i
    = \mathcal{O}_{i,\mathrm{FDF}}
    - \mathcal{O}_{i,\mathrm{FFT}}.
    \label{eq:paired-delta-O}
\end{equation}
The mean paired gain at each injected SNR is
\begin{equation}
    \begin{aligned}
    \overline{\Delta\mathcal{O}}
    &= \frac{1}{N_{\mathrm{MC}}}
       \sum_{i=1}^{N_{\mathrm{MC}}}\Delta\mathcal{O}_i \\
    &= \overline{\mathcal{O}}_{\mathrm{FDF}}
       - \overline{\mathcal{O}}_{\mathrm{FFT}}.
    \end{aligned}
    \label{eq:average-delta-O}
\end{equation}

\begin{figure}[!tb]
    \centering
    \includegraphics[width=\columnwidth]
    {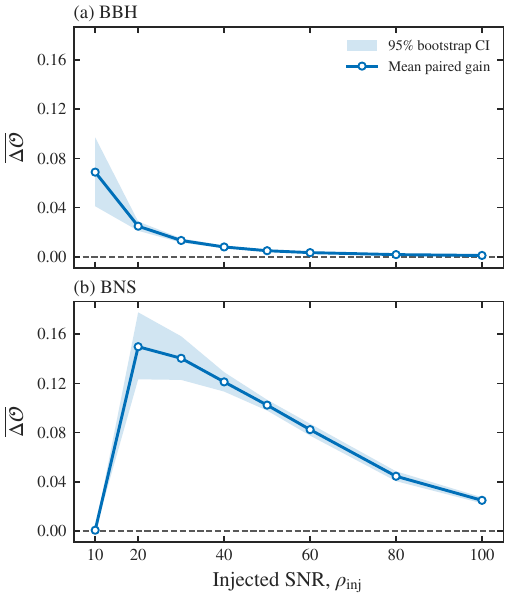}
    \caption{
        Mean paired reconstruction gain for (a) BBH and
        (b) BNS as a function of injected SNR.
        Shaded regions indicate pointwise $95\%$ confidence
        intervals obtained from $20\,000$ paired percentile
        bootstrap resamples of 200 injections, conditional
        on the fixed reference-noise realization.
        Dashed horizontal lines indicate zero gain.
    }
    \label{fig:mc-paired-gain}
\end{figure}

As shown in Fig.~\ref{fig:mc-paired-gain}(a), the mean
BBH reconstruction gain is largest at
$\rho_{\mathrm{inj}}=10$, reaching $0.0688$.
The gain decreases to $0.0249$ and $0.0133$ at
$\rho_{\mathrm{inj}}=20$ and $30$, respectively,
and becomes small at higher SNRs.
This behavior is consistent with the short-window
reconstruction results in Sec.~\ref{sec:geometry_ablation},
where the conventional Fourier representation already
achieves high reconstruction overlaps, leaving limited
room for further improvement.

For BNS signals [Fig.~\ref{fig:mc-paired-gain}(b)],
the mean gain is nearly zero at $\rho_{\mathrm{inj}}=10$,
but rises to $0.1498$ at $\rho_{\mathrm{inj}}=20$
and remains above $0.1$ over the tested SNR range
from $20$ to $50$.
At $\rho_{\mathrm{inj}}=100$, the mean gain is $0.0250$.
These gains describe the BNS configuration used in this experiment.

To further characterize the reconstruction performance
beyond the sample mean, we evaluate the fraction of
injections reaching the reference overlap level
$\mathcal{O}=0.8$ adopted in
Sec.~\ref{sec:geometry_ablation}:
\begin{equation}
    P_{0.8} = \frac{1}{N_{\mathrm{MC}}}
    \sum_{i=1}^{N_{\mathrm{MC}}}
    \mathbf{1}\!\left[\mathcal{O}_i\geq0.8\right].
    \label{eq:mc-high-overlap-fraction}
\end{equation}
Here $\mathbf{1}[\cdot]$ denotes the indicator function.
This fraction characterizes waveform reconstruction
quality rather than detection efficiency.

\begin{figure}[!tb]
    \centering
    \includegraphics[width=\columnwidth]
    {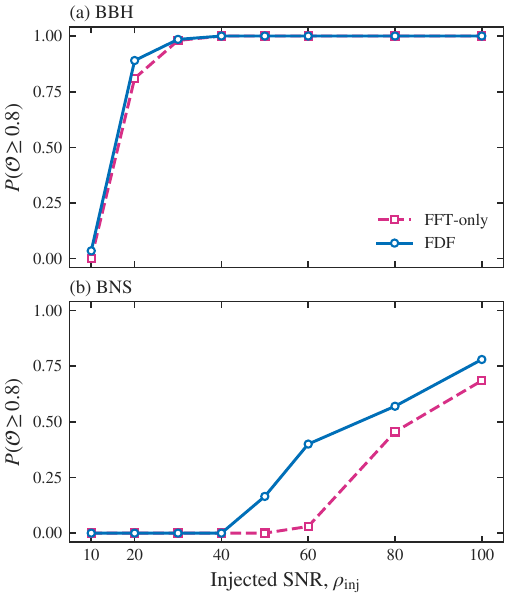}
    \caption{
        Fraction of injections achieving a reconstruction
        overlap of at least $0.8$ for (a) BBH and (b) BNS.
        Blue solid and magenta dashed lines denote FDF and
        its Fourier limit, respectively.
        Each fraction is evaluated over 200 injection samples.
    }
    \label{fig:mc-high-overlap}
\end{figure}

Figure~\ref{fig:mc-high-overlap}(a) shows that, for BBH
signals at $\rho_{\mathrm{inj}}=20$, approximately $89\%$
of the FDF reconstructions reach $\mathcal{O}\geq0.8$,
compared with approximately $81\%$ for the Fourier limit.
At $\rho_{\mathrm{inj}}\geq30$, nearly all samples reach
this level for both configurations.

For BNS signals [Fig.~\ref{fig:mc-high-overlap}(b)],
the fraction remains small at low SNRs but increases
more rapidly for FDF at intermediate SNRs.
At $\rho_{\mathrm{inj}}=60$, approximately $40\%$
of the FDF reconstructions reach $\mathcal{O}\geq0.8$,
compared with approximately $3\%$ for the Fourier limit.
Thus, the improvement in mean overlap is accompanied
by an increase in the fraction of injections reaching
the prescribed reconstruction quality.

The tested BBH configuration attains high absolute overlap at
moderate and high SNR. In the tested BNS configuration the gain over
the Fourier limit is larger at intermediate SNR, while the absolute
overlap is lower. The injection populations also differ in waveform
model and source parameters, and the window lengths and fractional-order
grids differ between configurations. The controlled comparisons in
Sec.~\ref{sec:controlled_scale_comparison} compare window lengths with
the physical chirp-rate grid and association gap held fixed.

\section{Application to Real LIGO Data}
\label{sec:real-data}

Having characterized the reconstruction performance 
of FDF through controlled numerical experiments and 
Monte Carlo injections, we now examine its applicability 
to real gravitational-wave detector data.
We first consider simulated BBH signals injected into 
real detector noise, followed by waveform reconstruction 
of observed gravitational-wave events.

\subsection{Waveform Reconstruction in Real Off-source Noise}
\label{sec:real-offsource}

Unlike the stationary colored Gaussian noise considered 
in Sec.~\ref{sec:monte-carlo}, real detector noise may 
contain nonstationary fluctuations and non-Gaussian 
disturbances.
To examine the contribution of adaptive chirp geometry 
under realistic noise conditions, we inject a simulated 
BBH waveform into H1 off-source data from the vicinity 
of GW150914.

The injected waveform is generated using the 
\texttt{IMRPhenomXPHM} model, with a minimum waveform 
frequency of $50~\mathrm{Hz}$ and an SNR cutoff frequency 
of $30~\mathrm{Hz}$.
The sampling rate and original data duration are 
$4096~\mathrm{Hz}$ and $160~\mathrm{s}$, respectively.
After whitening and removing $16~\mathrm{s}$ from 
each end, we obtain a $128~\mathrm{s}$ analysis segment.

Motivated by the scale-dependent reconstruction gains 
observed in Sec.~\ref{sec:geometry_ablation}, we adopt 
an analysis-window length of $M=1024$, corresponding 
to $T_w=0.25~\mathrm{s}$, with a nominal window overlap 
ratio of $90\%$.
The fractional-order search set is given by 
Eq.~\eqref{eq:alpha-grid}, with the statistical 
hyperparameters set to $p_{\mathrm{geo}}=0.005$, 
$p_{\mathrm{win}}=0.1$, $p_{\mathrm{trigger}}=0.01$, 
and $\tau_t=4.0$.

For comparison, we restrict the fractional-order search 
set to $\mathcal{A}=\{1\}$ while keeping all other 
processing parameters unchanged.
The injected waveform and noise realization are fixed, 
and the signal amplitude is rescaled to achieve 
\begin{equation}
    \begin{aligned}
        \rho_{\mathrm{inj}}\in\{&
        10,12,14,16,18,20,\\
        &30,40,50,60,80,100\}.
    \end{aligned}
\end{equation}
The reconstruction performance is evaluated using 
the overlap defined in Eq.~\eqref{eq:reconstruction-overlap}.


\begin{figure}[!tb]
    \centering
    \includegraphics[width=\columnwidth]
    {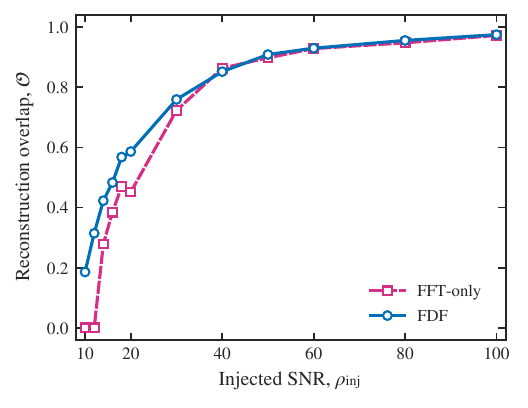}
    \caption{
        Reconstruction overlap as a function of injected 
        SNR for a BBH waveform injected into real H1 
        off-source noise.
        Blue circles and magenta squares denote FDF and 
        FFT-only, respectively.
        Both configurations process identical injection 
        data with an analysis-window length of $M=1024$.
    }
    \label{fig:real-offsource-overlap}
\end{figure}

Figure~\ref{fig:real-offsource-overlap} shows that the reconstruction
overlaps generally increase with injected SNR for both configurations.
For this injection in H1 noise, FDF increases the overlap from
$0.452$ to $0.586$ at $\rho_{\mathrm{inj}}=20$.
The gains at $\rho_{\mathrm{inj}}=50$ and $80$ are smaller, with
overlaps increasing from $0.898$ to $0.909$ and from $0.947$ to $0.955$,
respectively. At $\rho_{\mathrm{inj}}=40$, the overlap is lower for FDF.
The SNR dependence in this example is measured for one waveform
and one noise segment.


\begin{figure}[!tb]
    \centering
    \includegraphics[width=\columnwidth]
    {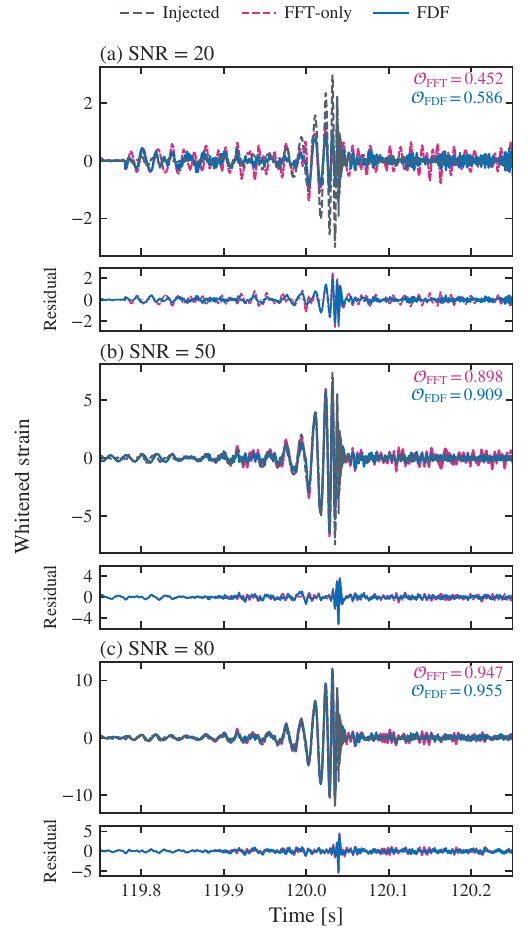}
    \caption{
        Waveform reconstructions and corresponding 
        residuals for a BBH signal injected into real 
        H1 off-source noise at injected SNRs of 
        (a) 20, (b) 50, and (c) 80.
        Blue solid and magenta dashed lines denote the FDF and
        FFT-only reconstructions, respectively. Gray dashed lines denote
        the whitened injected waveform.
        The lower panel of each group shows the 
        corresponding reconstruction residuals.
        Reconstruction overlaps are evaluated over 
        the full analysis segment and indicated in 
        the upper panels.
    }
    \label{fig:real-offsource-waveforms}
\end{figure}

To examine how the reconstruction gains manifest 
in the time domain, 
Fig.~\ref{fig:real-offsource-waveforms} presents the 
reconstructed waveforms and residuals at three 
representative injected SNRs.

For each reconstruction configuration, we define 
the time-domain residual as
\begin{equation}
    r_j[n]
    =
    h_{\mathrm{true}}[n]
    -
    \widehat{h}_j[n],
    \qquad
    j\in\{\mathrm{FFT},\mathrm{FDF}\},
    \label{eq:reconstruction-residual}
\end{equation}
where $h_{\mathrm{true}}[n]$ is the whitened injected 
waveform and $\widehat{h}_j[n]$ is the corresponding 
reconstructed waveform.

At $\rho_{\mathrm{inj}}=20$, both configurations 
recover part of the dominant waveform structure 
near coalescence, although considerable discrepancies 
remain in the reconstructed amplitudes and oscillatory 
structures.
FDF achieves a higher reconstruction overlap, 
indicating improved overall agreement with the 
injected waveform.

At $\rho_{\mathrm{inj}}=50$, both configurations 
recover more of the inspiral structure, and their 
reconstructed waveforms become increasingly 
consistent with the injection.
The residuals reveal localized discrepancies 
that are less readily distinguishable in the 
waveform comparison alone.

At $\rho_{\mathrm{inj}}=80$, both configurations 
achieve reconstruction overlaps above $0.94$.
Nevertheless, appreciable residuals remain near 
coalescence, where rapid phase and amplitude 
variations limit the accuracy of the local 
linear-chirp approximation.

These observations are consistent with the 
reconstruction characteristics identified in 
Sec.~\ref{sec:geometry_ablation}.
Although adaptive dechirping improves the overall 
waveform agreement in these examples, it does not 
eliminate all local reconstruction errors.


\begin{figure}[!tb]
    \centering
    \includegraphics[width=\columnwidth]
    {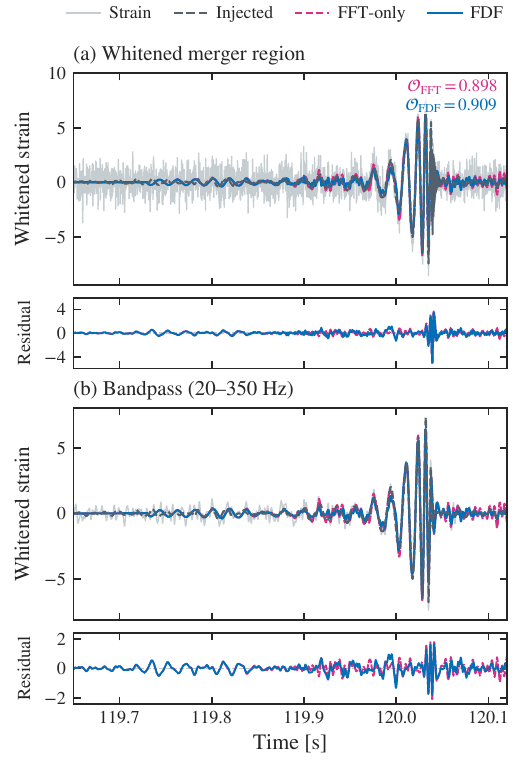}
    \caption{
        Local waveform reconstruction and residuals 
        in real H1 off-source noise at an injected 
        SNR of $50$.
        (a) Whitened strain, injected waveform, 
        reconstructed waveforms, and corresponding 
        residuals near coalescence.
        (b) Corresponding results after bandpass 
        filtering between $20$ and $350~\mathrm{Hz}$.
        Light-gray solid lines denote the whitened 
        strain, while the remaining plotting conventions 
        follow Fig.~\ref{fig:real-offsource-waveforms}.
        The bandpass filtering is applied only for 
        visualization.
    }
    \label{fig:real-offsource-detail}
\end{figure}

To further examine the reconstruction behavior 
in the presence of real detector noise, 
Fig.~\ref{fig:real-offsource-detail} presents 
a detailed comparison at $\rho_{\mathrm{inj}}=50$.

As shown in Fig.~\ref{fig:real-offsource-detail}(a), 
both configurations extract the dominant chirp 
structure from the whitened strain despite the 
underlying noise fluctuations.
The corresponding residuals exhibit pronounced 
local variations near coalescence, indicating 
remaining discrepancies between the reconstructed 
and injected waveforms.

Figure~\ref{fig:real-offsource-detail}(b) shows 
the corresponding waveforms and residuals after 
bandpass filtering between $20$ and $350~\mathrm{Hz}$.
The filtering suppresses out-of-band fluctuations 
and facilitates the comparison of reconstruction 
errors within the displayed frequency band.

The remaining residuals indicate that the 
reconstruction discrepancies are not exclusively 
associated with out-of-band components.
In particular, residual structures near 
coalescence persist after bandpass filtering, 
reflecting the limitations of waveform recovery 
within the fixed-scale framework.

The overlap and residual comparisons thus provide 
complementary descriptions of reconstruction 
performance: the former quantifies the overall 
waveform agreement, while the latter identifies 
the temporal distribution of reconstruction errors.

In this off-source example, the overlap improvements coexist with
residual errors near rapidly evolving parts of the waveform.
We next examine the reconstruction of observed 
gravitational-wave events.

\subsection{Reconstruction of Observed BBH Events}
\label{sec:real-bbh}

Following the off-source injection experiments,
we apply FDF directly to on-source strain data
containing observed BBH signals.
We select two events with different waveform
morphologies: GW150914 and GW241011\_233834.
The former represents a relatively high-mass BBH
system and is analyzed independently in H1 and L1,
while the latter provides a lower-mass BBH example
with a more extended inspiral structure.

The detector strain data are obtained from the
Gravitational Wave Open Science Center (GWOSC)
at a sampling rate of $4096~\mathrm{Hz}$.
Let $t_c^{\mathrm{geo}}$ denote the reference
geocentric coalescence time.
The on-source analysis interval is defined as
\begin{equation}
    I_s =
    [t_c^{\mathrm{geo}}-120,\,
     t_c^{\mathrm{geo}}+8],
    \label{eq:onsource-interval}
\end{equation}
with all time offsets expressed in seconds.
Two representative reference-noise intervals
preceding the event are selected as
\begin{equation}
    \begin{aligned}
        I_{r,1}
        &=
        [t_c^{\mathrm{geo}}-682,\,
         t_c^{\mathrm{geo}}-554],\\
        I_{r,2}
        &=
        [t_c^{\mathrm{geo}}-400,\,
         t_c^{\mathrm{geo}}-272].
    \end{aligned}
    \label{eq:reference-intervals}
\end{equation}
Each interval has a duration of $128~\mathrm{s}$
and is temporally separated from the on-source
analysis interval.
The data conditioning follows Sec.~II~A, with
a low-frequency cutoff of $20~\mathrm{Hz}$,
a Tukey taper parameter of $0.1$, and a whitening
padding duration of $16~\mathrm{s}$.

Motivated by the scale-dependent reconstruction
behavior examined in Sec.~\ref{sec:geometry_ablation},
we adopt analysis-window lengths of $M=100$ and
$M=256$ for GW150914 and GW241011\_233834,
corresponding to window durations of approximately
$0.0244~\mathrm{s}$ and $0.0625~\mathrm{s}$,
respectively.
The nominal window overlap ratio, fractional-order
search set, and statistical hyperparameters follow
the BBH configuration adopted in
Sec.~\ref{sec:real-offsource}.

Unlike the injection experiments, the underlying
noise-free waveforms of observed events are not
directly known.
We therefore examine both the temporal morphology
of the reconstructed waveforms and their frequency
evolution relative to the observed time-frequency
structures.

To characterize the frequency information preserved
by FDF, we construct the analytic signal of the
event-level reconstructed waveform,
\begin{equation}
    z_{\mathrm{rec}}(t)
    =
    \widehat{h}_{\mathrm{event}}(t)
    +i\mathcal{H}
    [\widehat{h}_{\mathrm{event}}](t),
    \label{eq:rec-analytic-signal}
\end{equation}
where $\mathcal{H}$ denotes the Hilbert transform.
The reconstructed instantaneous frequency is then
estimated as
\begin{equation}
    \widehat{f}_{\mathrm{rec}}(t)
    =
    \frac{1}{2\pi}
    \frac{\mathrm{d}}{\mathrm{d}t}
    \operatorname{unwrap}
    \left[\arg z_{\mathrm{rec}}(t)\right].
    \label{eq:rec-instantaneous-frequency}
\end{equation}
The phase derivative is evaluated numerically
on the discrete time grid.
To suppress unstable frequency estimates in
low-amplitude regions, we retain samples within
the reconstruction support whose analytic
amplitudes satisfy
\begin{equation}
    |z_{\mathrm{rec}}(t)|
    \geq
    0.05
    \max_{t'\in I_{\mathrm{vis}}}
    |z_{\mathrm{rec}}(t')|,
    \label{eq:frequency-amplitude-mask}
\end{equation}
where $I_{\mathrm{vis}}$ denotes the displayed
time interval.
Only finite frequency estimates within the
displayed frequency band are retained.
The resulting estimates are subsampled at
regular time intervals for visualization.

For each detector, we present the original
whitened waveform, its bandpass-filtered
representation, and the Q-transform of the
observed strain overlaid with the reconstructed
instantaneous-frequency estimates.
The bandpass filtering is implemented using
a Butterworth filter with an order parameter
of four, applied in both forward and backward
directions.
The Q-transform is computed from the
bandpass-filtered whitened strain over
$Q\in[4,64]$, with median energy normalization
and without additional whitening.

The bandpass filtering, Q-transform, and
instantaneous-frequency estimation are performed
after waveform reconstruction and do not enter
the FDF reconstruction procedure.


\subsubsection{GW150914}
\label{sec:gw150914}

We first consider GW150914, whose prominent
late-inspiral and merger signal provides a
representative example of short-duration BBH
waveform reconstruction.
The H1 and L1 strain data are processed
independently using the same FDF configuration.

\begin{figure*}[!tp]
    \centering
    \includegraphics[width=\textwidth]
    {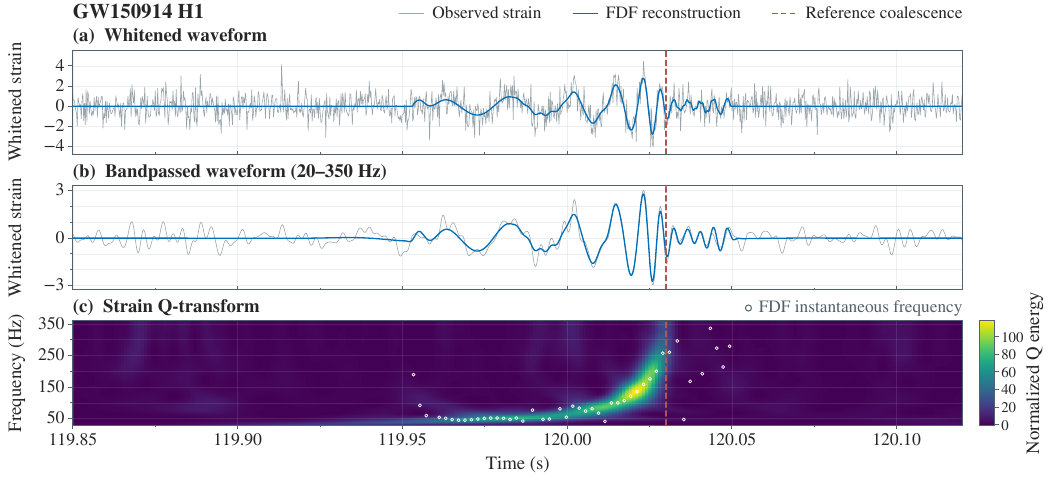}
    \caption{
        FDF reconstruction of GW150914 in H1.
        The top panel shows the original whitened
        strain and reconstructed waveform.
        The middle panel shows the corresponding
        waveforms after bandpass filtering between
        $20$ and $350~\mathrm{Hz}$.
        The bottom panel presents the Q-transform
        of the bandpass-filtered whitened strain.
        White circles denote instantaneous-frequency
        estimates derived from the FDF reconstruction,
        subsampled in time for visual clarity.
        Gray and blue lines denote the observed
        strain and FDF reconstruction, respectively.
        The red vertical dashed line marks the
        reference coalescence time.
    }
    \label{fig:gw150914-h1}
\par\medskip
    \centering
    \includegraphics[width=\textwidth]
    {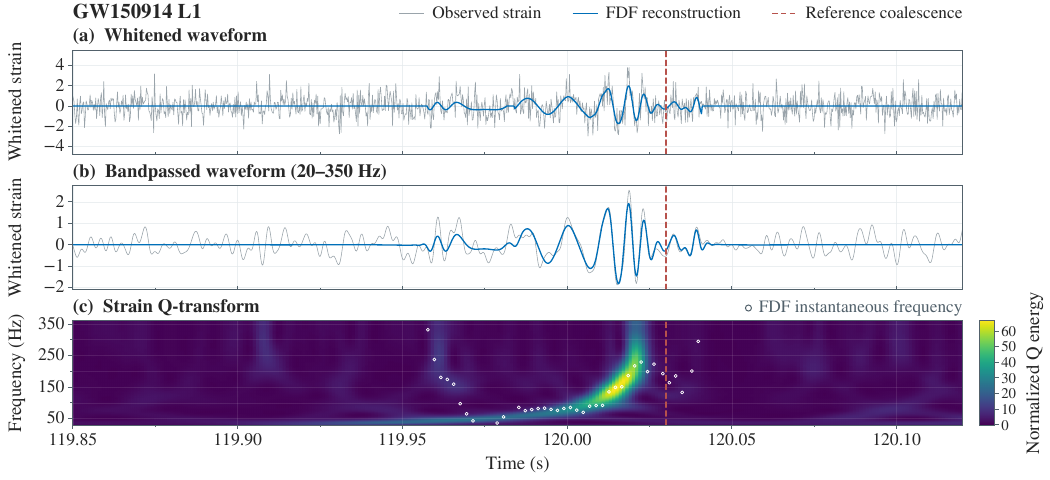}
    \caption{
        FDF reconstruction of GW150914 in L1.
        The panel definitions and plotting conventions
        follow Fig.~\ref{fig:gw150914-h1}.
        The reconstruction is performed independently
        of the H1 data.
    }
    \label{fig:gw150914-l1}
\end{figure*}

As shown in Fig.~\ref{fig:gw150914-h1}, FDF
recovers a localized oscillatory waveform from
the H1 strain, exhibiting increasing oscillation
frequency and amplitude toward coalescence.
The bandpass-filtered comparison reveals
agreement between the reconstructed waveform
and the dominant oscillatory structure of the
observed strain.
In the time-frequency plane, the instantaneous
frequencies derived from the reconstructed
waveform follow the prominent inspiral track,
particularly during the frequency acceleration
preceding coalescence.
Scattered deviations appear near the boundaries
of the reconstructed waveform and around
coalescence, where the instantaneous-frequency
estimate becomes less reliable.

Figure~\ref{fig:gw150914-l1} presents the
corresponding reconstruction in L1.
Despite differences in detector response and
noise background, FDF recovers a similar
characteristic chirp morphology.
The agreement in chirp morphology is a qualitative observation from
two separate single-detector reconstructions.


\subsubsection{GW241011\_233834}
\label{sec:gw241011}

We next consider GW241011\_233834, a lower-mass
BBH event exhibiting a more extended inspiral
structure than GW150914.
This event provides a complementary setting
for examining the recovery of frequency
evolution over a longer signal duration.

\begin{figure*}[!tp]
    \centering
    \includegraphics[width=\textwidth]
    {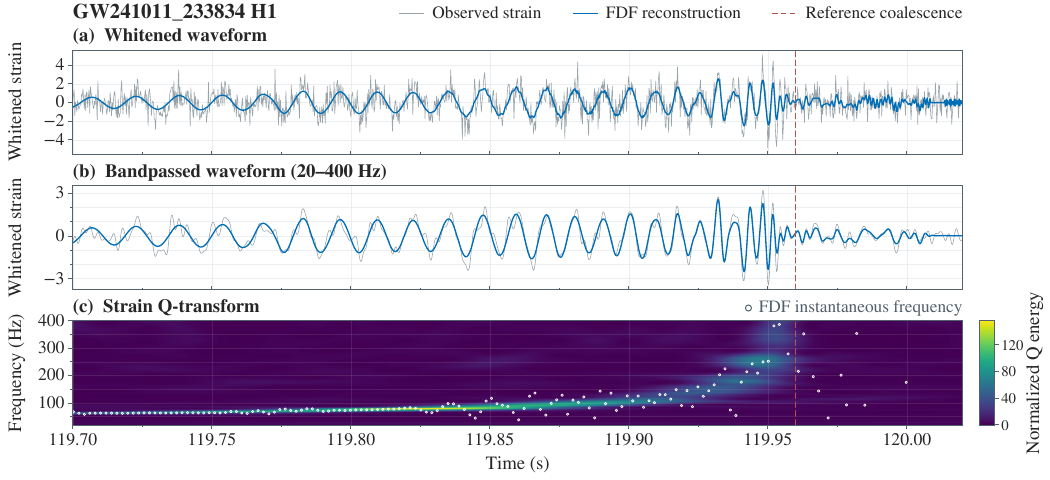}
    \caption{
        FDF reconstruction of GW241011\_233834
        in H1.
        The panel definitions and plotting conventions
        follow Fig.~\ref{fig:gw150914-h1}, with a
        visualization frequency band of
        $20$--$400~\mathrm{Hz}$.
    }
    \label{fig:gw241011-h1}
\end{figure*}

As shown in Fig.~\ref{fig:gw241011-h1}, FDF
recovers an extended oscillatory waveform
containing multiple inspiral cycles preceding
coalescence.
The corresponding instantaneous-frequency
estimates follow the observed low-frequency
chirp track over an extended time interval.

As the signal approaches coalescence, the
estimated frequencies increase along the
accelerating time-frequency track, although
more pronounced scatter appears during the
late inspiral and merger.
These deviations may arise from noise
contamination, waveform reconstruction errors,
and the sensitivity of phase differentiation
to local amplitude variations.

The localized oscillations and their frequency evolution are
qualitatively consistent with an inspiral. The instantaneous-frequency
estimates and the Q-transform both derive from the H1 strain, so their
agreement provides a morphological check on the reconstruction.

\subsection{Reconstruction of an Observed BNS Event}
\label{sec:real-bns}

The preceding BBH analyses illustrate the ability of FDF
to recover characteristic waveform structures and local
frequency evolution from observed signals.
We now consider the long-duration BNS event GW170817
to examine whether such frequency information can be
preserved when complete waveform reconstruction
becomes more difficult.

The selection of on-source and reference-noise intervals,
data conditioning, and instantaneous-frequency estimation
follow Sec.~\ref{sec:real-bbh}.
Unlike the BBH analyses, we present the Q-transform
with and without instantaneous-frequency estimates
in separate panels to highlight the correspondence
between the reconstructed frequency evolution and
the observed time-frequency track.

For GW170817, we retain the BNS configuration adopted
in Sec.~IV, with an analysis-window length of $M=2048$,
corresponding to $T_w=0.5~\mathrm{s}$.
The fractional-order search set is given by
\begin{equation}
    \mathcal{A}
    =
    \{1.000,1.001,\ldots,1.049\}.
\end{equation}
The statistical hyperparameters are set to
$p_{\mathrm{geo}}=0.005$,
$p_{\mathrm{win}}=0.01$,
$p_{\mathrm{trigger}}=0.01$, and $\tau_t=4.0$.

The reconstruction is performed independently on the
H1 and L1 strain data obtained from the GWOSC
GW170817-v2 release~\cite{gw170817-cleaned}.
Both detectors use the publicly released noise-subtracted
strain with a duration of $2048~\mathrm{s}$ and a sampling
rate of $4096~\mathrm{Hz}$.
In particular, the instrumental transient preceding
coalescence in L1 has been removed in the released
data~\cite{pankow2018glitch}.
No additional glitch subtraction is performed within
the FDF framework.

\begin{figure*}[!tp]
    \centering
    \includegraphics[width=\textwidth]
    {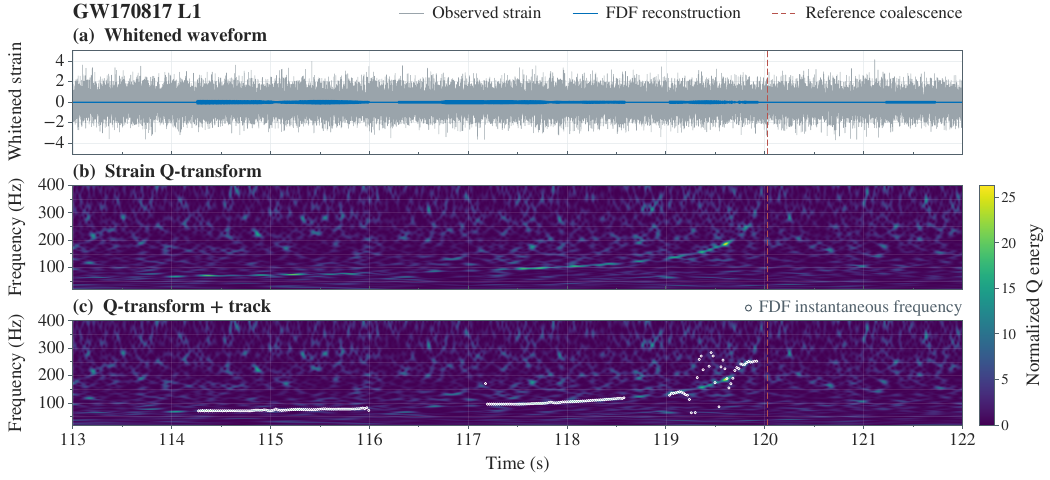}
    \caption{
        FDF reconstruction of GW170817 in L1.
        (a) Whitened strain and reconstructed waveform.
        (b) Q-transform of the observed strain in the
        $20$--$400~\mathrm{Hz}$ band.
        (c) Same Q-transform overlaid with the reconstructed
        instantaneous-frequency estimates (white circles).
        The remaining plotting conventions follow
        Fig.~\ref{fig:gw150914-h1}.
    }
    \label{fig:gw170817-l1}
\par\medskip
    \centering
    \includegraphics[width=\textwidth]
    {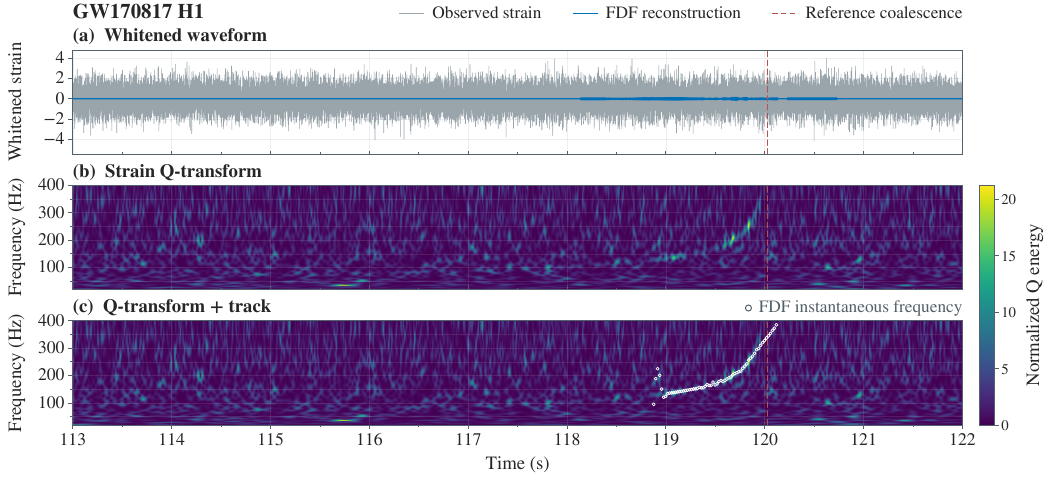}
    \caption{
        FDF reconstruction of GW170817 in H1.
        The panel definitions and plotting conventions
        follow Fig.~\ref{fig:gw170817-l1}.
    }
    \label{fig:gw170817-h1}
\end{figure*}

Figure~\ref{fig:gw170817-l1}(a) shows the reconstruction
obtained from the L1 strain.
Unlike the relatively continuous waveforms recovered
for the BBH events, the BNS reconstruction consists
of several temporally separated oscillatory segments.

Nevertheless, the instantaneous-frequency estimates
in Fig.~\ref{fig:gw170817-l1}(c) follow portions of
the extended inspiral track observed in
Fig.~\ref{fig:gw170817-l1}(b).
In particular, the reconstructed segments between
approximately $114$ and $119~\mathrm{s}$ exhibit
frequency evolution consistent with the observed
low-frequency chirp structure.

Closer to coalescence, the estimated frequencies
exhibit larger deviations and increased scatter.
Although the observed chirp track extends across
the displayed inspiral interval, the corresponding
waveform is only partially recovered.

A complementary result is obtained in H1, as shown
in Fig.~\ref{fig:gw170817-h1}.
Despite the weak amplitude of the reconstructed
waveform relative to the whitened detector noise
in Fig.~\ref{fig:gw170817-h1}(a), its instantaneous-frequency
estimates trace a pronounced accelerating chirp structure
during the late inspiral, as shown in
Fig.~\ref{fig:gw170817-h1}(c).
This correspondence is more readily identified in
the time-frequency plane than through the time-domain
waveform alone.

These observations highlight a distinction between
local frequency-information recovery and complete
event-level waveform reconstruction.
Even when the reconstructed waveform has limited
temporal coverage, the retained oscillatory components
can preserve portions of the observed frequency evolution.

The incomplete reconstruction is consistent with the
threshold-driven mechanism introduced in Sec.~II.
Weak local signal components may fail to satisfy the
statistical trigger or sparse coefficient-selection
criteria, limiting their contribution to the final
WOLA synthesis.
The fixed analysis scale, higher-order phase variations,
and detector noise may further limit waveform recovery.

The GW170817 reconstructions retain parts of the chirp
track in both detectors. The remaining gaps limit comparisons of the
time-domain waveform over the full inspiral.

\section{Discussion}
\label{sec:discussion}

FDF estimates local chirp geometry with the FrFT and applies a
unitary dechirp transform before sparse coefficient selection. When
a quadratic phase describes the window and the search grid resolves
its chirp rate, the transform can concentrate the signal in
coefficients that survive thresholding. Rapid amplitude evolution
and higher-order phase terms can limit that concentration near
coalescence.

The BBH experiments distinguish a gain over the Fourier limit from
the absolute quality of the reconstruction. In the archived grid,
$M=1024$ yielded a larger mean gain. The absolute FDF overlap was
higher at $M=256$ in 64 of the 88 matched mass--SNR points,
using the numerical tie tolerance specified in
Sec.~\ref{sec:scale_dependent_reconstruction}.
In the controlled comparison of Sec.~\ref{sec:controlled_scale_comparison},
which held the physical chirp-rate grid and the event-association gap
fixed, the larger mean gain at $M=1024$ recurred in one of
the three new noise pairs. At injected SNR 20, $M=1024$ gave a positive
overlap gain in all six tested mass--noise combinations. For
$40+40\,M_\odot$, the intersection of the selected window supports
covered nearly all of the injected energy in the scoring
interval in each new noise pair, and FDF also reduced the
truth-normalized waveform error. These cases support improved
waveform fidelity when the selected event supports already
enclose the signal.
Near threshold, the grid can change which event the pipeline selects.
In the archived $40+40\,M_\odot$, SNR-10 example,
widening the short-window grid moved the selected event near the
injection and increased overlap. The truth-normalized error
also increased. Event localization, normalized overlap, and
waveform error provide complementary measures of recovery.

The Monte Carlo study in Sec.~\ref{sec:monte-carlo} extends the paired
overlap comparison to BBH and BNS populations in colored Gaussian noise.
Its intervals are conditional on the reference noise held fixed within
each experiment. The results describe the respective populations and
their different window lengths and chirp-rate grids.
The off-source injection study in Sec.~\ref{sec:real-data} illustrates
the overlap and residual behavior for a BBH waveform in one segment
of measured H1 noise. In the two on-source BBH examples, reconstructed
frequency evolution is consistent with the observed tracks. For
GW170817, the retained oscillations follow parts of the inspiral track
and leave gaps in the time-domain waveform. Weak local components can
fail the trigger or coefficient-selection criteria.

\subsection{Limitations}
\label{sec:limitations}

Each run uses a fixed window duration $T_w$ and a finite chirp-rate
grid. For locally linear frequency evolution, $|\dot f|T_w^2$ estimates the
frequency drift across a window in units of the Fourier-bin spacing.
When this drift is small, dechirping has little frequency spread to
compensate. Increasing $T_w$ can help retain weak portions of an inspiral,
but the cubic phase term in Eq.~\eqref{eq:higher-order-phase-expansion}
then grows with $|\ddot f|T_w^3$. Recovery also requires sufficient
local signal power for the coefficients and windows to pass selection.
These scales motivate a multiscale test with a Fourier control using
the same candidate window lengths and selection rule, along with
calibration across scales and consistent synthesis across window lengths.

The pipeline groups triggered windows by temporal proximity
and reconstructs the group containing the highest-scoring window.
If no window crosses the threshold, the pipeline returns no candidate. Instrumental transients and changes in
the noise distribution can affect both the reference calibration and
the event selected for reconstruction. Event-level false-alarm
probabilities must be calibrated after applying the full candidate-selection
procedure. The single-detector output leaves inter-detector consistency
untested.

\subsection{Comparison with chirplet and wavelet methods}
\label{sec:chirplet-comparison}

We encountered the best chirplet-chain study~\cite{chassande2006bcc}
late in the present work. Its constraints on frequency evolution
suggest a way to extend FDF. The current pipeline estimates one
chirp rate per window and links triggered windows by temporal
proximity. A track-based extension could accumulate evidence across
neighboring windows with compatible frequencies and chirp rates before
applying an event threshold. The selected coefficients could then be
synthesized with the existing inverse transform and overlap-add
procedure. An ablation with fixed transforms and synthesis could
test whether track-based association recovers more of a weak
inspiral. Comparisons with the best chirplet-chain search could
measure frequency-track error, track coverage, and candidate recovery
at a common false-alarm probability per analysis segment, estimated
from independent noise-only segments.

For a supplied candidate interval, chirplet-based BayesWave and
the invertible wavelet $Qp$-transform provide waveform-reconstruction
baselines~\cite{gw-chirplet,virtuoso2024wavelets}. BayesWave infers a
superposition of chirplets, while the wavelet $Qp$-transform reconstructs
the signal from a selected region of a chirp-adapted wavelet
representation. A comparison on common BBH and BNS injections into
independent off-source data should use the same scoring intervals
and band. The normalized waveform error, fraction of injected
signal energy within the recovered support, and runtime would
quantify the trade-off between fidelity and computational cost.

\subsection{Prospects for next-generation observatories}
\label{sec:future-observatories}

The projected low-frequency sensitivity of the Einstein Telescope
and Cosmic Explorer would extend the time that compact binaries spend
in band~\cite{maggiore2020et,hall2021ce}. The gaps in the GW170817
reconstruction motivate testing whether longer windows and association
along a continuous frequency track can recover weak early inspiral
segments. A network implementation would need to account for the
relative arrival times and detector responses. Simulations with isolated
and overlapping signals~\cite{pizzati2022overlap} could test whether
track association preserves waveform fidelity in a more crowded band.

For space-based detection, a distinct test would inject massive
black-hole binary chirps into simulated Laser Interferometer Space
Antenna (LISA) time-delay interferometry channels~\cite{colpi2024lisa}.
The analysis would need to account for the time-dependent instrument
response, channel noise, and unresolved Galactic foreground. A
comparison with a Fourier representation in the same channels could
determine which portions of a track benefit from dechirping at the
longer time scales of the millihertz band.

\section{Conclusion}
\label{sec:conclusion}

We introduced the FrFT Dechirp Filter (FDF), a single-detector method for
template-free reconstruction of gravitational-wave transients. FDF
estimates local chirp rates with the fractional Fourier transform,
uses them to construct a unitary dechirp transform, and combines
reference-noise calibration, sparse coefficient selection, and weighted
overlap-add synthesis. Numerical checks verified energy conservation
and invertibility of the dechirp transform before coefficient selection.

The controlled BBH experiments show that the overlap gain over the
Fourier limit depends on the window length, the chirp-rate search grid,
and the noise realization. For the $40+40\,M_\odot$ injections at $M=1024$ and SNR 20,
FDF reduced the normalized waveform error in each of the three new
noise pairs. The windows selected by both methods covered nearly all
the injected energy in the scoring interval. Near threshold,
changes in the selected event can dominate the overlap gain.
In the paired Monte Carlo results with fixed reference noise, at injected
SNR 30 the mean overlap increased from $0.9184$ to $0.9317$ for the tested
BBH injections and from $0.1693$ to $0.3098$ for the tested BNS injections.

The off-source BBH injection in measured H1 noise illustrates the method
on detector data. The reconstructions of GW150914, GW241011\_233834,
and GW170817 supply qualitative comparisons with the observed
time-frequency structure. The gaps in GW170817 motivate tests of
multiscale reconstruction and track-based event association.
A direct comparison with chirp-adapted reconstructions would
establish the relative waveform fidelity and computational cost
for the same candidate data.

\begin{acknowledgments}

Z. Z. acknowledges support from the Taiji Lab
undergraduate programme and thanks H. W. for his scientific guidance
and valuable discussions throughout this work.

We thank Elena Cuoco for her work on the Wavelet
Detection Filter (WDF)~\cite{cuoco2026wdf},
which inspired the development of FDF.

We acknowledge the LIGO Scientific Collaboration,
the Virgo Collaboration, and KAGRA for making
gravitational-wave data publicly available through
the Gravitational Wave Open Science Center
(GWOSC, \url{https://gwosc.org}).

The code needed to reproduce the results is being prepared
for public release on GitHub. Readers who would like access before
the public release may contact the corresponding author.

\end{acknowledgments}

\appendix

\section{Definition and Discretization of the FrFT Operator}
\label{app:frft_operator}

The fractional Fourier transform (FrFT) generalizes the
conventional Fourier transform by introducing a continuous
rotation angle in the time-frequency plane. For a
fractional order $\alpha$, we define the rotation angle as
\begin{equation}
    \phi_\alpha = \frac{\pi\alpha}{2}.
\end{equation}

For $\sin\phi_\alpha \neq 0$, the continuous FrFT of
a function $x(u)$ is defined by
\begin{equation}
    \mathcal{F}_{\alpha}\{x\}(v)
    =
    \int_{-\infty}^{\infty}
    K_\alpha(v,u)x(u)\,du,
    \label{eq:app_frft_continuous}
\end{equation}
where the transformation kernel is
\begin{equation}
\begin{aligned}
    K_\alpha(v,u)
    ={}& C_\alpha
    \exp\Bigl\{i\pi\bigl[(u^2+v^2)\cot\phi_\alpha\\
    &\qquad {}-2uv\csc\phi_\alpha\bigr]\Bigr\},
\end{aligned}
\label{eq:app_frft_kernel}
\end{equation}
with the normalization factor
\begin{equation}
    C_\alpha
    =
    \sqrt{1-i\cot\phi_\alpha}.
    \label{eq:app_frft_normalization}
\end{equation}
The principal branch of the complex square root is
adopted. At $\alpha=1$, the kernel reduces to the
ordinary Fourier kernel,
\begin{equation}
    K_1(v,u)=\exp(-i2\pi uv).
\end{equation}

For numerical implementation, consider an analysis
window containing $M$ uniformly sampled data points.
We introduce the dimensionless centered coordinates
\begin{equation}
    \xi_m
    =
    \frac{m-\lfloor M/2\rfloor}{\sqrt{M}},
    \qquad
    m=0,\ldots,M-1,
    \label{eq:app_frft_coordinate}
\end{equation}
with coordinate spacing
\begin{equation}
    \Delta\xi=\frac{1}{\sqrt{M}}.
\end{equation}
The geometry search uses an integer-centered grid. For even $M$,
this origin differs by half a sample from the midpoint used in the
unitary dechirp operator [Eq.~\eqref{eq:local-time-coordinate}].

The continuous FrFT integral is approximated by
a discrete kernel summation,
\begin{equation}
    X_{\alpha,k}
    =
    \Delta\xi
    \sum_{m=0}^{M-1}
    K_\alpha(\xi_k,\xi_m)x[m].
    \label{eq:app_frft_discrete}
\end{equation}

Accordingly, the discrete geometric analysis operator
$G_\alpha\in\mathbb{C}^{M\times M}$ is defined by
\begin{equation}
\begin{aligned}
    [G_\alpha]_{km}
    ={}&
    \frac{C_\alpha}{\sqrt{M}}
    \exp\Bigl\{
    i\pi\bigl[
    (\xi_m^2+\xi_k^2)\cot\phi_\alpha
    \\
    &\hspace{1.8cm}
    -2\xi_m\xi_k\csc\phi_\alpha
    \bigr]
    \Bigr\}.
\end{aligned}
\label{eq:app_frft_matrix}
\end{equation}

The fractional-domain coefficient vector is therefore
obtained through the matrix-vector product
\begin{equation}
    X_\alpha=G_\alpha x.
\end{equation}

At $\alpha=1$, the discrete operator becomes
\begin{equation}
    [G_1]_{km}
    =
    \frac{1}{\sqrt{M}}
    \exp(-i2\pi\xi_k\xi_m),
    \label{eq:app_frft_fft}
\end{equation}
which corresponds to the normalized centered DFT.
It is equivalent to the conventional normalized DFT
under the corresponding input and output index
rearrangements.

We emphasize that $G_\alpha$ is obtained by discretizing
the continuous FrFT kernel and is used exclusively for
geometric order estimation. This finite-dimensional
quadrature operator is not assumed to be exactly unitary
for arbitrary fractional orders. It is distinct from the
adaptive unitary dechirp operator $U_{k_f^{\mathrm{eff}}}$
introduced in Sec.~\ref{sec:frft-unitary}, whose unitarity follows from
its explicit construction as the product of a normalized
DFT matrix and a unit-modulus diagonal matrix.

\section{Geometric Mapping Between Fractional Order and Chirp Rate}
\label{app:chirp_mapping}

We derive the relation between the fractional order
$\alpha$ and the physical chirp rate $k_f$ under the
local linear-chirp approximation.

Consider the positive-frequency component of a
locally linear chirp,
\begin{equation}
    h(\tau)
    =
    A\exp\left[
    i\left(
    2\pi f_0\tau
    +\pi k_f\tau^2
    +\varphi_0
    \right)
    \right],
    \label{eq:app_chirp_signal}
\end{equation}
where $f_0$ is the instantaneous frequency at the
local time origin, $k_f=df/dt$ is the physical chirp
rate, and $\varphi_0$ is a constant phase.

To match the discretization in
Appendix~\ref{app:frft_operator}, we take
\begin{equation}
    \tau_m
    =
    \frac{m-\lfloor M/2\rfloor}{f_s}.
\end{equation}
Changing the time origin of a linear chirp shifts the
constant and linear phase coefficients while leaving the quadratic
coefficient unchanged.

Using the dimensionless coordinate $\xi_m$, the
physical time coordinate satisfies
\begin{equation}
    \tau_m
    =
    \frac{\sqrt{M}}{f_s}\xi_m.
    \label{eq:app_time_scaling}
\end{equation}

Substitution into Eq.~\eqref{eq:app_chirp_signal}
gives the dimensionless quadratic phase term
\begin{equation}
    \pi k_f\tau_m^2
    =
    \pi\frac{k_fM}{f_s^2}\xi_m^2.
    \label{eq:app_chirp_quadratic}
\end{equation}

We define the dimensionless chirp parameter
\begin{equation}
    \kappa
    =
    \frac{k_fM}{f_s^2}
    =
    \frac{k_fT_w}{f_s},
    \label{eq:app_chirp_dimensionless}
\end{equation}
where $T_w=M/f_s$ is the analysis-window duration.

Applying the FrFT kernel in
Eq.~\eqref{eq:app_frft_kernel} to the chirp signal,
the total quadratic phase coefficient with respect
to the input coordinate $\xi_m$ becomes
\begin{equation}
    \pi\left(
    \kappa+\cot\phi_\alpha
    \right)\xi_m^2.
    \label{eq:app_total_quadratic}
\end{equation}

The linear-chirp phase is compensated when this
quadratic coefficient vanishes, namely,
\begin{equation}
    \kappa+\cot\phi_\alpha=0.
    \label{eq:app_chirp_condition}
\end{equation}

Consequently,
\begin{equation}
\begin{aligned}
    \kappa
    &=-\cot\phi_\alpha
    \\
    &=\tan\left(
    \phi_\alpha-\frac{\pi}{2}
    \right)
    \\
    &=\tan\left[
    \frac{\pi}{2}(\alpha-1)
    \right].
\end{aligned}
\label{eq:app_chirp_rotation}
\end{equation}

Combining Eqs.~\eqref{eq:app_chirp_dimensionless}
and~\eqref{eq:app_chirp_rotation}, we obtain
\begin{equation}
    \boxed{
    k_f(\alpha)
    =
    \frac{f_s}{T_w}
    \tan\left[
    \frac{\pi}{2}(\alpha-1)
    \right]
    }.
    \label{eq:app_chirp_mapping}
\end{equation}

This expression provides the geometric mapping used
in Sec.~\ref{sec:frft-geometry}. In particular, $\alpha=1$ corresponds
to $k_f=0$, recovering the ordinary Fourier geometry.
For $\alpha>1$ within the considered search interval,
the mapping yields positive chirp rates.

The derivation describes the ideal phase-matching
condition for a local linear-chirp component.
For finite-duration noisy signals with nonlinear
frequency evolution, the optimal fractional order
is estimated from the concentration of the
discrete FrFT coefficients rather than from an
exact global phase-matching condition.

\section{Monte Carlo Overlap Distributions}
\label{app:mc-overlap-distributions}

\begin{figure*}[!p]
    \centering
    \includegraphics[width=\textwidth]
    {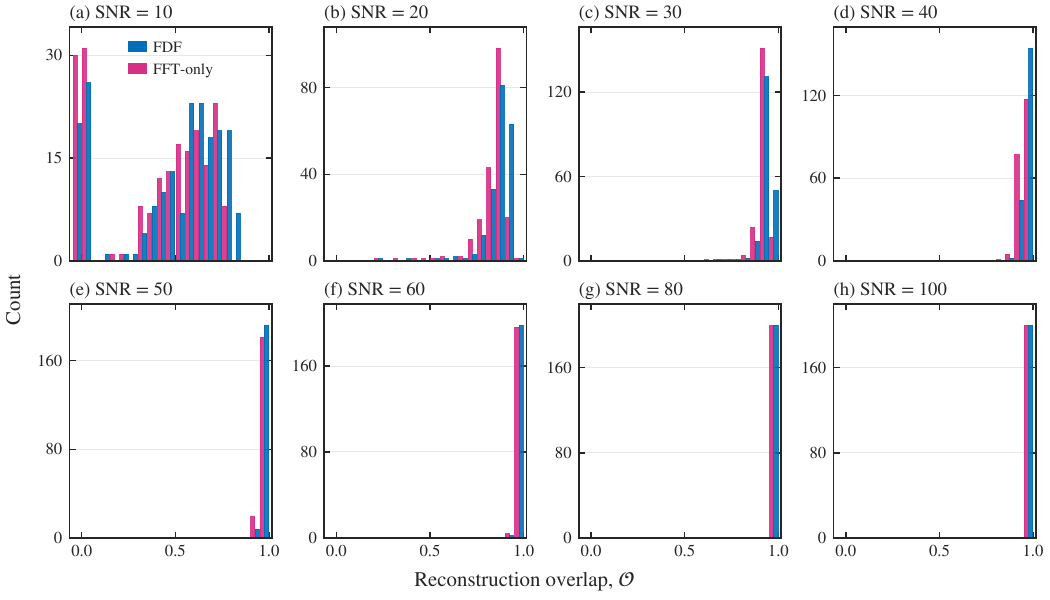}
    \caption{
        Empirical distributions of BBH reconstruction overlaps
        at eight injected SNRs for $M=256$.
        Blue and magenta bars denote FDF and its Fourier limit,
        respectively. Each panel contains 200 paired injections.
        The overlap bin width is $0.05$.
    }
    \label{fig:mc-bbh-distributions}
\par\medskip
    \centering
    \includegraphics[width=\textwidth]
    {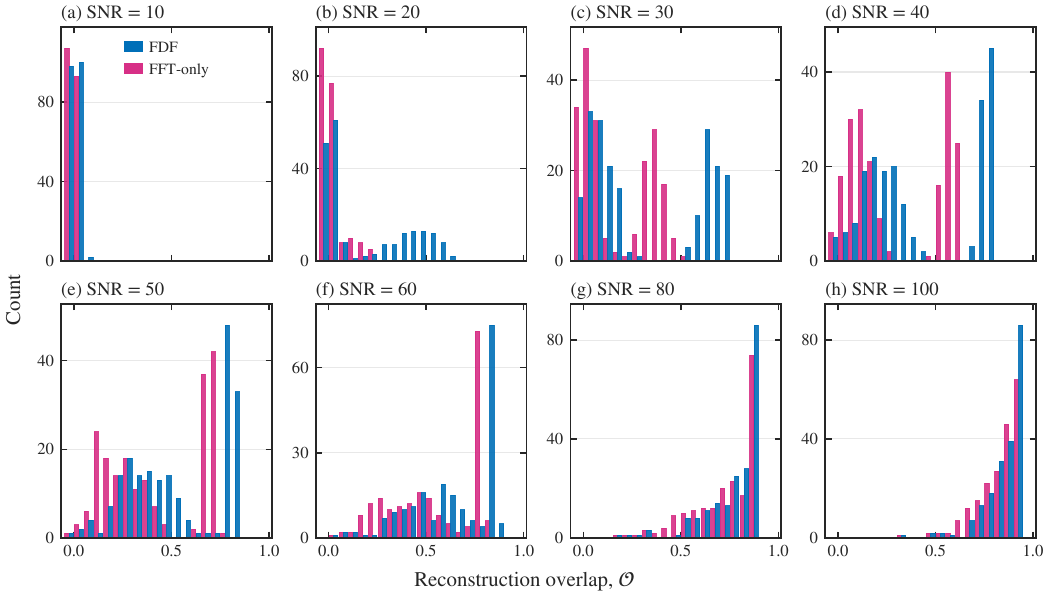}
    \caption{
        Empirical distributions of BNS reconstruction overlaps
        at eight injected SNRs for $M=2048$.
        The plotting conventions follow
        Fig.~\ref{fig:mc-bbh-distributions}.
    }
    \label{fig:mc-bns-distributions}
\end{figure*}

Figures~\ref{fig:mc-bbh-distributions} and
\ref{fig:mc-bns-distributions} show the empirical overlap
distributions underlying Fig.~\ref{fig:mc-overlap} for
BBH and BNS signals, respectively.
Each panel contains 200 reconstructions for each configuration
at the indicated injected SNR, using a common overlap bin
width of $0.05$.
The distributions complement the mean, median, and percentile
intervals reported in Sec.~\ref{sec:mc-performance} and
illustrate the variation in reconstruction quality across
individual injections.
The vertical scale is chosen separately for each panel to
retain visibility of the distributions at all SNRs.

\FloatBarrier

\bibliographystyle{apsrev4-2}
\bibliography{references}

\end{document}